%% file: GWEMcoincidences.tex
\documentclass[aps,prd,twocolumn,superscriptaddress,nofootinbib,amsmath,amssymb]{revtex4-2}

\usepackage{graphicx}
\usepackage{bm}
\usepackage{xcolor}
\usepackage[colorlinks=true,linkcolor=blue,citecolor=blue,urlcolor=blue]{hyperref}
\usepackage[normalem]{ulem}

\newcommand{\SNfixed}{\textsc{SN-fixed}}
\newcommand{\allsky}{\textsc{all-sky}}
\newcommand{\R}{\mathcal{R}}
\newcommand{\I}{\mathcal{I}}
\input{numbers}

\begin{document}

\title{
Chance coincidences and the odds of gravitational-wave--supernova associations
}

\author{Paul D. Lasky}
\email{paul.lasky@monash.edu}
\affiliation{School of Physics and Astronomy, Monash University, Clayton VIC 3800, Australia}
\affiliation{OzGrav: The ARC Centre of Excellence for Gravitational Wave Discovery, Australia}
\affiliation{Department of Physics and Astronomy, University of British Columbia, Vancouver, British Columbia, V6T1Z4, Canada}
\author{Fiona Panther}
\affiliation{School of Physics, Mathematics and Computing, University of Western Australia, 35 Stirling Highway, Crawley 6009, Australia}
\affiliation{OzGrav: The ARC Centre of Excellence for Gravitational Wave Discovery, Australia}
\author{Nikhil Sarin}
\affiliation{Kavli Institute for Cosmology Cambridge, Madingley Road, Cambridge CB3 0HA, United Kingdom}
\affiliation{Institute of Astronomy, University of Cambridge, Madingley Road, Cambridge CB3 0HA, United Kingdom}
\affiliation{OzGrav: The ARC Centre of Excellence for Gravitational Wave Discovery, Australia}

\date{\today}

\begin{abstract}
Only one gravitational-wave source has a confirmed electromagnetic counterpart, but associations with other transients continue to be proposed. A recent theoretical proposal is that disks formed in core-collapse supernovae fragment into compact objects that merge within hours to days of the explosion, so that a supernova could be accompanied by gravitational-wave merger signals. We calculate the Bayesian odds that a gravitational-wave candidate and a supernova share a common origin, using a framework that applies to any claimed electromagnetic counterpart.
As a case study, we consider the association of the sub-threshold candidates S190910d and S190910h with the Type IIb supernova SN~2019rsq proposed by~\citeauthor{yang26}. Remaining agnostic to the physical mechanism, and under the most optimistic assumptions, we find that the probability that S190910h is associated with SN~2019rsq is at most $\approx\OxihRsq$, that for S190910d at most $\OxidRsq$, and that for both $<\PbothRsq$. A catalogue search like the one that identified this system has an $\approx20\%$ probability of finding a gravitational-wave pair as close as S190910d and S190910h by chance. Two other recently proposed associations also fall well short of the odds required for a confident association. In general, the odds of association are the fraction of gravitational-wave signals that originate in supernovae divided by the number of supernovae expected by chance within the localisation volume and timing window. S190910h would need a localisation $\sim100$ times smaller to be confidently associated with SN~2019rsq, and S190910d one $\sim10^8$ times smaller. We give a simple scaling relation for these odds, together with a publicly available notebook that evaluates them from public data products. We recommend that this calculation be applied before any association is claimed.
\end{abstract}

\maketitle

\section{Introduction}
\label{sec:intro}

GW170817 remains the only gravitational-wave source with a confirmed electromagnetic counterpart~\cite{GW170817a,GW170817b}. However, associations between other gravitational-wave candidates and electromagnetic transients continue to be proposed. Indeed, recent theoretical work has opened a new channel: gravitational instability may fragment the accretion disks of collapsing massive stars into compact objects that subsequently merge~\cite{piro07,metzger24,chen25,lerner26,baibhav26}, so that a core-collapse supernova could be accompanied by one or more gravitational-wave signals within hours to days of the explosion. Three such associations have now been proposed, each between a stripped-envelope supernova and one or more low-significance gravitational-wave candidates: SN~2019rsq with S190910d and S190910h~\cite{yang26}, AT~2025ulz with S250818k~\cite{kasliwal25}, and SN~2025adtq with S251112cm~\cite{hall26}.

Such claims can be tested against a simple null hypothesis: that the gravitational-wave candidate and the supernova are unrelated, and coincide by chance. The tools for this test are well established, in both frequentist and Bayesian frameworks, and should be a standard part of any proposed association, particularly when the gravitational-wave candidates are sub-threshold and poorly localised. Sky localisations can then span a thousand to tens of thousands of square degrees, while optical surveys such as the Zwicky Transient Facility classify more than a thousand supernovae each year~\cite{ZTFBTS1,ZTFBTS2,ZTFBTS3}, so chance coincidences between unrelated events are common, and will become more so as the numbers of gravitational-wave alerts and classified supernovae grow.
Here, we apply the Bayesian odds of association of~\citeauthor{ashton18}~\cite{ashton18} to gravitational-wave--supernova pairs and calculate the probability that a catalogue search produces such a coincidence by chance. We use the proposed association of SN~2019rsq with S190910d and S190910h~\cite{yang26} as a detailed case study, and apply the calculation, using only public data products, to the other proposed associations.

\citeauthor{yang26}~\cite{yang26} claim that two sub-threshold gravitational-wave candidates, S190910d and S190910h, which arrived about seven hours apart, were both produced in a fragmenting disk around the Type IIb supernova SN~2019rsq. If all three signals came from the same system, it would be only the second multimessenger gravitational-wave source after GW170817~\cite{GW170817a,GW170817b}, the first gravitational-wave source associated with a core-collapse supernova, and direct evidence for the disk-fragmentation mechanism.

For this case study, we calculate the Bayesian odds that each gravitational-wave candidate is associated with the supernova, using our own parameter estimation of the public LIGO-Virgo-KAGRA~\cite{aasi15,acernese15,akutsu21} data and remaining agnostic about the proposed physical mechanism. We find no evidence that either candidate is associated with SN~2019rsq. Even if every low-mass gravitational-wave candidate originated in a fragmenting supernova disk, the probability of association would be at most $\approx\OxihRsq$ for S190910h and $\OxidRsq$ for S190910d, and $<\PbothRsq$ for both together. In reality the fraction of such candidates arising in supernovae is likely much smaller: GW170817, the one low-mass merger with an identified counterpart, had no accompanying supernova~\cite{GW170817b}.

We also show that configurations like this one are expected by chance. Reproducing \citeauthor{yang26}'s catalogue search, we cross-match 43 public gravitational-wave alerts from the third gravitational-wave observing run (O3) to the end of the second part of the fourth observing run (O4b) with 601 stripped-envelope supernovae from the ZTF Bright Transient Survey (BTS)~\cite{ZTFBTS1,ZTFBTS2,ZTFBTS3}. 
The sky-localisation and timing criteria stated in their Methods return 36--37 gravitational-wave--supernova pairs, consistent with the $\approx31$ expected from random coincidences alone; the narrower, subtype-dependent timing windows used in their search return ten pairs, against $\approx10$ expected. Under the stated criteria, six of these supernovae are paired with two or more gravitational-wave candidates, and in two cases the candidates are separated by less than five days: SN~2019rsq, and the Type Ic-BL SN~2025tt, with three gravitational-wave candidates detected within 26 hours. The latter falls outside the Type Ic-BL window used in their search, and is in any case unphysical: all three are confident binary black holes at luminosity distances of 0.9--3.2\,Gpc~\cite{GWTC5}, whereas SN~2025tt is at $\approx200$\,Mpc and exploded after all three triggers.
We show that a search like that of~\citeauthor{yang26} has an $\approx20\%$ chance of finding at least one gravitational-wave pair as close as S190910d and S190910h, and an $\approx6$--$12\%$ chance of also finding a supernova in their overlap region.
This is not the probability that the association is real, but the probability that unrelated events produce a configuration this striking by chance alone: roughly one in ten searches like that of~\citeauthor{yang26} would find a triplet like SN~2019rsq even if no gravitational-wave candidate ever originated in a supernova. Such a coincidence corresponds to a significance of less than $2\sigma$, well short of the $3\sigma$ usually taken as tentative evidence, and far below the $5\sigma$ required for a discovery.

Finally, we ask what it would take to confidently associate a gravitational-wave candidate with a supernova. The odds of association reduce to the fraction of such candidates that originate in supernovae, divided by the number of supernovae of the relevant class expected by chance within the gravitational-wave localisation volume during the timing window. A confident association therefore requires a well-localised signal, and even then holds only if a substantial fraction of such signals genuinely arise in supernovae.

We also apply the calculation, using only public data products, to the two other proposed associations, AT~2025ulz with S250818k~\cite{kasliwal25} and SN~2025adtq with S251112cm~\cite{hall26}. Neither approaches the odds required for a confident association: even if every such gravitational-wave candidate originated in a supernova of the relevant class, the odds are $\approx0.4$ and $\approx0.5$, respectively, and at most $\approx2$ for AT~2025ulz under the most generous timing assumptions. Although we focus on supernovae, the calculation applies to any proposed association between a gravitational-wave candidate and a class of transient with a known volumetric rate. Moreover, it requires only a public sky map, an estimate of the time of the transient, and the rate. We recommend it be applied before such associations are claimed.

Our manuscript is set out as follows: In Section~\ref{sec:odds}, we describe the odds of association, the bAyesian Coincident Detection Criteria~\cite[AC/DC;][]{ashton18}, and evaluate them for S190910d, S190910h and SN~2019rsq. In Section~\ref{sec:chance-coincidences}, we reproduce the catalogue search of~\citeauthor{yang26}, and determine the probability of getting chance pairs from unrelated observations. In Section~\ref{sec:what_would_it_take}, we show the timing and sky overlap it would take to give a confident association between a gravitational-wave candidate and a supernova explosion, and in Appendix~\ref{sec:appendix_odds} we show how the odds can be evaluated from public data products and apply this to the other proposed associations. We conclude in Section~\ref{sec:conclusion}, which includes a discussion of recommended calculations for future claims of gravitational-wave--supernova associations. 

\section{Odds calculation}\label{sec:odds}
Following~\citeauthor{ashton18}~\cite{ashton18}, the odds for common association versus chance coincidence between a gravitational-wave candidate and an electromagnetic counterpart are 
\begin{align}
    \mathcal{O}=\frac{\R_{\rm GW,EM}}{\R_{\rm GW}\R_{\rm EM}}\,\I_{t}\,\I_{\Omega,d_L}.\label{eq:overlap}
\end{align}
Here, $\R_{\rm GW}$ is the rate of gravitational-wave candidates of the kind under consideration, $\R_{\rm EM}$ is the rate of electromagnetic transients of the relevant class occurring within the volume spanned by the gravitational-wave distance prior, and $\R_{\rm GW,EM}$ is the rate of gravitational-wave candidates that share a common origin with such a transient. We denote $\I_{t}$ and $\I_{\Omega,d_L}$, respectively, as the temporal and three-dimensional spatial overlap integrals defined in the following subsections. Because $\mathcal{O}$ is a posterior odds for a specific gravitational-wave candidate--supernova pair, with prior odds set by the rates, no trials factor is needed for the number of pairs searched. That factor is required for the frequentist statistic quoted in~\citeauthor{yang26}.

The following three subsections move through each of the terms in Equation~\ref{eq:overlap} in reverse order, and evaluate them for our case study: the proposed association of S190910d and S190910h with SN~2019rsq~\cite{yang26}.

\subsection{Three-dimensional spatial overlap}\label{sec:overlap}
The three-dimensional spatial overlap integral can be calculated as the ratio of evidences between two models. One model, that we call \SNfixed, assumes the gravitational-wave candidate is at the same three-dimensional location as the electromagnetic counterpart. The other model, that we call \allsky, is agnostic in the sense that we use usual all-sky priors on the sky location $\Omega$, and standard uniform-in-comoving-volume priors on the luminosity distance $d_L$. The overlap integral is then~\cite{ashton18}
\begin{align}
    \mathcal{I}_{\Omega,d_L}(d_{\rm GW},d_{\rm EM})\equiv\frac{\mathcal{Z}_\SNfixed}{\mathcal{Z}_\allsky}, \label{eq:3Doverlap}
\end{align}
where the $\mathcal{Z}$'s are the Bayesian evidences of each model.

For this case study, we run parameter estimation on gravitational-wave candidates S190910d and S190910h with \textsc{Bilby}~\cite{ashton19,romeroshaw20} using the \textsc{dynesty}~\cite{speagle20} nested sampler. For each gravitational-wave candidate, we run two sets of parameter estimation using the \SNfixed{} and \allsky{} priors to calculate $\mathcal{Z}_\SNfixed$ and $\mathcal{Z}_\allsky$, respectively. For the \allsky{} runs, we use uniform-in-comoving-volume distance priors out to a maximum luminosity distance of \dLmaxD{} Gpc for S190910d and 600 Mpc for S190910h (we justify and explore the effect of these assumptions below). For the \SNfixed{} runs, we set the sky location to RA=$48.6571^\circ$ and dec=$-7.0124^\circ$, consistent with the location of the supernova, and use a distance prior of $\pi(d_L)=\mathcal{U}\left[110,160\right]\,{\rm Mpc}$.

S190910d is a three-detector candidate, originally identified as sub-threshold by the LIGO-Virgo-KAGRA (LVK) collaboration~\cite{GWTC2}, and subsequently analysed by Princeton's Institute for Advanced Study (IAS) group, who were the first to report full parameter estimation~\cite{olsen22}\footnote{The IAS paper~\cite{olsen22} only reports parameter estimation from a two-detector (HL) analysis, but in subsequent runs they use all three detectors. Those posterior distributions are publicly available here~\cite{IASPosteriors}, and are the ones we use throughout.}. We use publicly available data from the Gravitational Wave Open Science Center~\cite[GWOSC;][]{GWOSC1,GWOSC2} sampled at 4096 Hz, with 16-s analysis segments in the frequency range 20--1792 Hz. 
We use the \textsc{IMRPhenomXPHM}~\cite{phenomxphm} waveform, and include distance and coalescence-time marginalisation. The \allsky{} posterior is multimodal, so for this run we use 2000 live points (and 100 accepted steps per Markov chain), double our default of 1000 (60); this changes $\ln\mathcal{Z}_\allsky$ by only $\approx0.2$, well within the sampling uncertainty, but samples the low-mass-ratio mode more completely (we show detailed parameter-estimation results, as well as comparisons with the IAS group~\cite{olsen22,IASPosteriors} in Appendix~\ref{sec:pe_d}).

S190910h is a single-detector candidate seen only with the LIGO-Livingston observatory. To the best of our knowledge, parameter estimation has only previously been published for this event when conditioned on the location of SN~2019rsq~\cite{yang26}. We again use GWOSC data with a 256-s analysis segment, with the same sampling frequency and frequency range as above. We use the \textsc{IMRPhenomPv2\_NRTidalv2} waveform~\cite{dietrich19}, and also perform a consistency check with \textsc{IMRPhenomXPHM}~\cite{phenomxphm}. Our detailed parameter-estimation results are presented in Appendix~\ref{sec:pe_h}.

Figure~\ref{fig:sky_and_distance} shows sky (left panel) and distance (right panel) posteriors for our \allsky{} runs. In these figures, green is S190910h and blue (orange) are S190910d using our (IAS's) runs. The right-hand plot is striking---prima facie, it looks as though the distance to the supernova is inconsistent with the posteriors for S190910d; we note differences between our work and that of the IAS, which is interesting in its own right, but is explained by prior choices detailed in Appendix~\ref{sec:pe_d}.

\begin{figure*}
    \centering
    \includegraphics[width=0.95\textwidth]{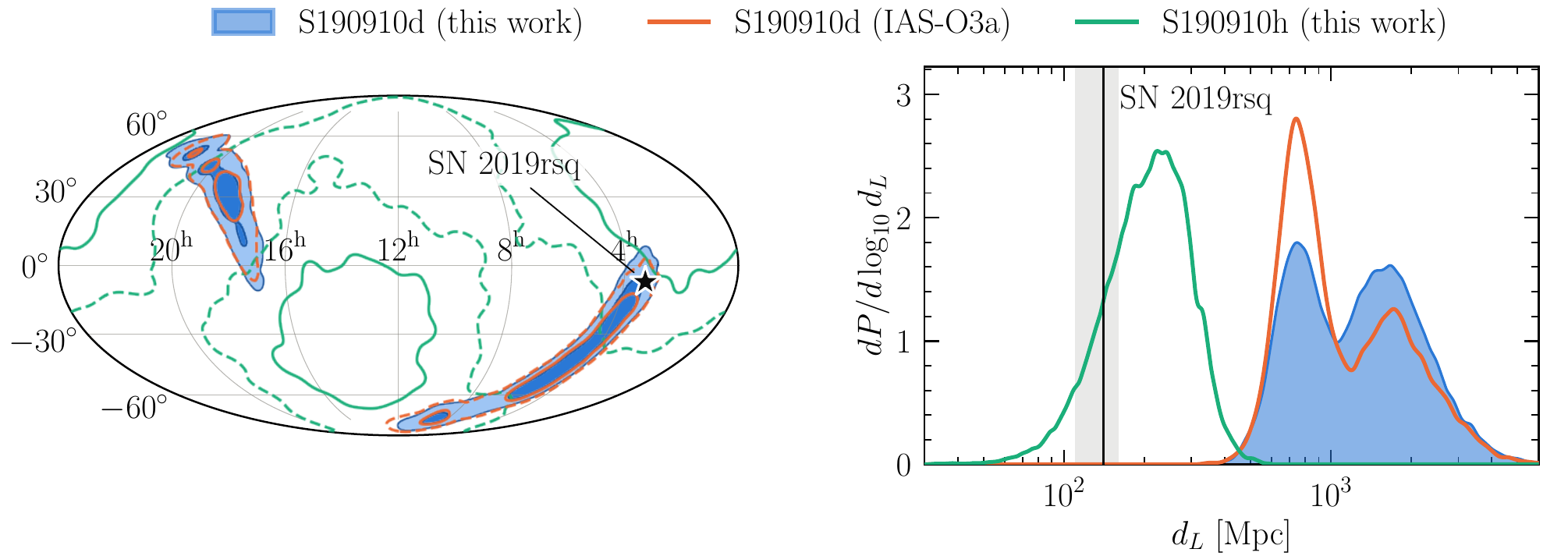} 
    \caption{Sky (left) and distance (right) posterior distributions for gravitational-wave candidates S190910h (green) and S190910d in blue (orange) using our (IAS's) runs. We also show the position of SN~2019rsq on the left panel as a star, and the luminosity distance with our prior bounds as the black line and shaded region on the right panel, respectively. For the skymap, solid and dashed curves are 50\% and 90\% credible regions, respectively. }
    \label{fig:sky_and_distance}
\end{figure*}

It can be misleading to look at these posterior distributions and judge the distance overlap, as there is little prior support for small distances compared to large distances due to the uniform-in-comoving-volume scaling, and our relatively large upper limit on the prior (\dLmaxD{} Gpc). We therefore calculate the overlap integral, Equation~\ref{eq:3Doverlap}. For S190910d, we find
\begin{align}
    \ln\mathcal{I}_{\Omega,d_L}(d_{\rm GW}^{\rm S190910d},d_{\rm EM}^{\rm SN~2019rsq})=\lnIdOmega.
\end{align}
This can be thought of as a Bayes factor (although not an odds ratio, which we return to below), saying that the data are $\approx\IdOmegaInv$ times less probable if the source sits at the supernova's position and distance than under the all-sky prior.

Note, in the above,  we have chosen the upper bound on our luminosity-distance prior to be \dLmaxD{} Gpc; choosing \dLmaxDAlt{} Gpc, say, would change the above result to $\ln \mathcal{I}=\lnIdOmegaAlt$; i.e., in the words of Nate Ruess, `it only gets much worse'~\cite{ruess15}. 

The overlap integral for S190910h is more positive, with 
\begin{align}
    \ln\mathcal{I}_{\Omega,d_L}(d_{\rm GW}^{\rm S190910h},d_{\rm EM}^{\rm SN~2019rsq})=\lnIhOmega.
\end{align}
Using the \textsc{IMRPhenomXPHM} waveform (i.e., without tides) instead gives $\ln\mathcal{I}_{\Omega,d_L}=\lnIhOmegaBBH$, implying waveform systematics shift this by $\approx0.3$, comparable to the sampling uncertainty of $\pm\lnIhOmegaErr$.
In other words, the S190910h data are about \IhOmega{} times more probable if the source sits at SN~2019rsq's sky position and distance than anywhere else in our all-sky prior and distance out to 600 Mpc. But, it is worth noting that nearly all of that comes from the supernova being at a distance where a signal-to-noise ratio (SNR) $\sim8$ single-detector binary neutron star merger is plausible, so any supernova at $\sim140$ Mpc would have a similar overlap integral.

Finally, one could note that we took a range on the luminosity distance for the \SNfixed{} run between 110 and 160 Mpc. We could have taken a point estimate at the estimated supernova distance of 140 Mpc, instead, which would only change our $\ln\mathcal{I}_{\Omega,d_L}$ numbers in the second decimal place; i.e., too small to be concerned with.

\subsection{Timing overlap}\label{sec:timing}
The timing term in the odds (Equation~\ref{eq:overlap}) is the overlap between the supernova's explosion epoch and the gravitational-wave arrival time, given the delay between core collapse and merger expected under the common-origin hypothesis,
\begin{align}
    \I_t \equiv \int {\rm d}t_{\rm exp}\; p(t_{\rm exp}\,|\,d_{\rm EM})\; \pi(t_{\rm GW}-t_{\rm exp}\,|\,{\rm CA}),
\end{align}
where CA stands for `common association'.
The light curve of SN~2019rsq does not sample shock breakout or shock cooling, so the explosion epoch is not measured directly. Following~\citeauthor{yang26}, we instead infer it from the epoch of peak brightness and the rise-time distribution of Type IIb supernovae: $t_{\rm exp} = t_{\rm peak} - (1+z)\,t_{\rm rise}$, with $t_{\rm rise}\sim\mathcal{U}[16,26]$\,d in the rest frame and $z=0.0312$. We take the $r$-band peak from public ZTF photometry, with $t_{\rm peak} = {\rm MJD}\,58760.3\pm1$\,d. This places the explosion within ${\rm MJD}\,58733.5$--$58743.8$, a window $\approx10$\,d wide that begins $\approx2.6$\,d before S190910d. It is worth noting that, without ultraviolet photometry, the connection between rise time and the supernova's actual explosion time is not well calibrated. 

For the delay, we adopt $\pi(\Delta t\,|\,{\rm CA})$ to be a log-uniform distribution between 1 hr and 3 d, motivated by the prompt channel~\cite{metzger24,chen25} of the fragmenting-disk model~\cite{piro07}, in which direct gravitational-wave inspirals of disk-born fragments occur within hours to days of collapse~\cite{metzger24}. Both candidates fall inside the explosion window, giving $\I_t = \ItdRsq\,{\rm d}^{-1}$ for S190910d and $\I_t = \IthRsq\,{\rm d}^{-1}$ for S190910h. These values are close to the maximum possible for a window of this width; approximately $(10.3\,{\rm d})^{-1}$.

Because the explosion window is much wider than the delay window, $\I_t$ is essentially insensitive to the details of the disk-merger model. A uniform delay distribution over the same range gives a slightly smaller value ($0.075\,{\rm d}^{-1}$ for S190910d), whereas the few-body scattering channel, which can extend delays to weeks or months~\cite{baibhav26,yang26}, would lower $\I_t$ by a factor of $\lesssim2$ for delays out to $\sim2$\,months. In other words, the timing term tests only whether the gravitational-wave events lie within a $\sim10$-day explosion window. It does not test the hour-scale delays the model predicts.

These numbers should be regarded as optimistic for the association for two reasons. First, the rise-time distribution describes the general Type IIb population, but \citet{yang26} identify SN~2019rsq as a fast-evolving, FBOT-like event. A shorter rise would move the explosion epoch later, and a rise of $\sim12$\,d would place both candidates $\sim12$\,d \emph{before} the explosion, driving $\I_t$ to zero. Second, in the above we have not used the pre-peak ZTF non-detection at ${\rm MJD}\,58750.4$ ($r>20.0$, at least 1\,mag below peak, $\approx10$\,d before maximum), which is in mild tension with a typical $\sim24$-day Type IIb rise; we comment more on this below.

\begin{figure}
    \centering
    \includegraphics[width=\columnwidth]{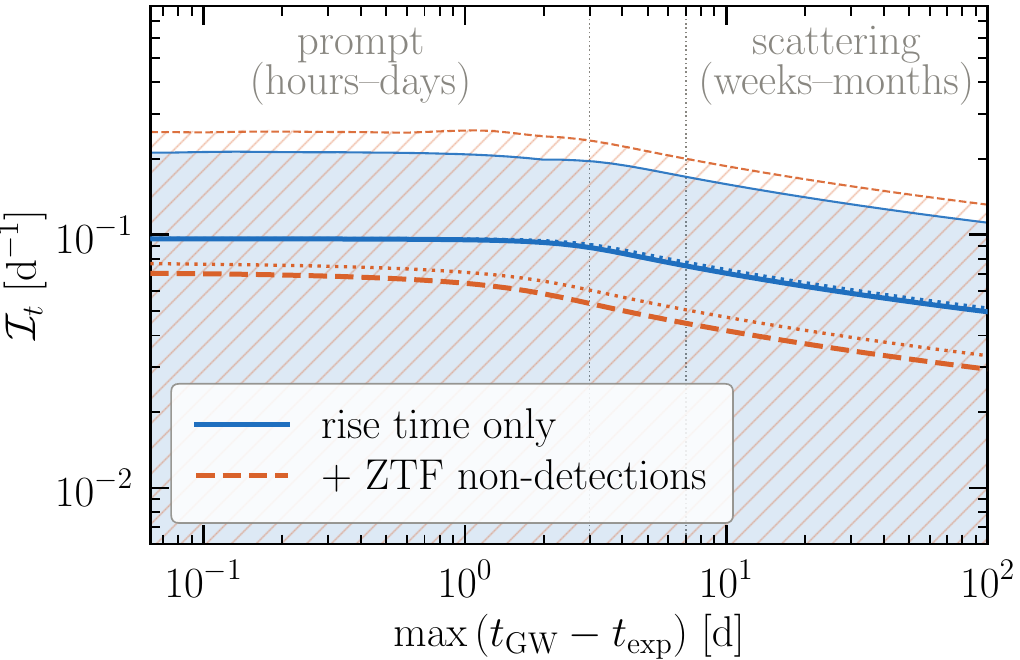} 
    \caption{Timing overlap $\I_t$ as a function of the maximum collapse-to-merger delay $\max\left(t_{\rm GW}-t_{\rm exp}\right)$. The solid blue and dashed orange curves are for S190910d, whereas the two coloured dotted curves are for S190910h. The blue curves infer the explosion epoch from the Type IIb rise-time distribution alone; the orange also require SN~2019rsq to be fainter than the pre-discovery ZTF limits. The coloured bands (only shown for S190910d as they are almost identical for S190910h) span the 5th--95th percentile over rise-time assumptions within~\citeauthor{yang26}'s range; both lower edges fall below the plotted range. Vertical dotted lines separate the prompt (hours--days) and few-body scattering (weeks--months) delay regimes of the fragmenting-disk model.}
    \label{fig:timing}
\end{figure}

Figure~\ref{fig:timing} shows how $\I_t$ depends on the above assumptions. We take the delay to be log-uniform between 1\,hr and $\max(t_{\rm GW}-t_{\rm exp})$, as the $\tau\propto a_0^4R_{\rm form}^4$ scaling of the inspiral times (where $a_0$ is the initial binary separation and $R_{\rm form}$ is the fragmentation radius) spreads the delays over orders of magnitude. For delays of up to 3\,d, this gives $\I_t=\ItdRsq\,{\rm d}^{-1}$ for S190910d and $\IthRsq\,{\rm d}^{-1}$ for S190910h, and $\I_t$ declines only slowly if the delays extend to the weeks--months of the scattering channel. Within~\citeauthor{yang26}'s range of rise times, the most optimistic assumption (a narrow rise-time distribution centred on $\approx25$\,d, placing the explosion in the few days before S190910d) raises the log odds by at most $\approx+1$. At the other extreme, rise times at the short end of the range place the explosion \emph{after} both candidates implying $\I_t$ goes to zero. Requiring consistency with the pre-discovery ZTF non-detections lowers the baseline to $\I_t=0.054\,{\rm d}^{-1}$ for S190910d and $0.061\,{\rm d}^{-1}$ for S190910h. An earlier peak epoch, or a broader uncertainty on it (up to 3\,d), changes $\I_t$ by $\lesssim20\%$. A later one, however, moves the explosion window past the candidates: shifting $t_{\rm peak}$ later by 2 (3)\,d lowers $\I_t$ by a factor of $\approx1.6$--$1.9$ ($\approx4$--$5$) for the two candidates. This matters because the $r$-band peak is poorly sampled, and stripped-envelope supernovae typically peak later in $r$ than in $g$~\cite[e.g.,][]{barbarino21}.

\subsection{Rate estimates}
The final term to evaluate for Equation~\ref{eq:overlap} is the relative rates. We begin by defining an unknown (and, at this stage, unknowable) quantity
\begin{align}
    \xi=\frac{\R_{\rm GW,EM}}{\R_{\rm GW}},\label{eq:xi}
\end{align}
which is the fraction of gravitational-wave candidates of the kind considered here (low-mass, binary neutron star- or neutron star-black hole-like) that originate in supernova fragmenting disks; $\xi=1$ would mean every such candidate does.

We expect $\xi\ll1$. If $\xi\sim1$, this would imply fragmentation in supernova disks is the dominant channel for low-mass compact binary mergers. However, GW170817 had a kilonova and short gamma-ray burst in an early-type host galaxy with no supernova. That is, the one low-mass merger with an identified counterpart did not arise in a supernova. Theoretical work also suggests that forming compact objects through disk fragmentation is difficult: finite-temperature pressure support and neutrino cooling are significant obstacles, at least for sub-solar-mass neutron stars~\cite{cheong26}.

The other piece of the rate calculation is $\R_{\rm EM}$, which we write as 
\begin{align}
    \R_{\rm EM}=\R_{\rm class}V_{\rm eff}(d_{L,\rm max}),
\end{align}
where $\R_{\rm class}$ is specifically the rate of the relevant supernova class, and $V_{\rm eff}(d_{L, \rm max})$ is the effective volume of our gravitational-wave prior. 
Because $\I_{\Omega,d_L}$ is computed relative to the same prior, the arbitrary upper limit $d_{L,\rm max}$ cancels between $\R_{\rm EM}$ and $\I_{\Omega,d_L}$; the odds do not depend on it.

We take three values for $\R_{\rm class}$ to display our ignorance of the details of this calculation (and also the robustness against various assumptions). In particular, we use $\R_{\rm class}$ to be that of all stripped-envelope supernovae, all Type IIb supernovae, and all fast Type IIb supernovae, although we also show this as a continuous variable in Figure~\ref{fig:odds}. Following~\citeauthor{yang26}, we get the rates for each of these from~\citeauthor{pessi25}~\cite{pessi25} (although also see~\citeauthor{ho23}~\cite{ho23} for fast Type IIbs). Those rates and their uncertainties are shown in Table~\ref{tab:rates}. We note that for fast Type IIbs, we introduce another unknown $f$, which is the fraction of all Type IIbs that are considered fast. 

\begin{table}
    \caption{Volumetric rates of the supernova classes considered.}
    \label{tab:rates}
    \begin{ruledtabular}
    \begin{tabular}{lcc}
        EM class & Rate [${\rm Mpc}^{-3}\,{\rm yr}^{-1}$] & Ref. \\
        \hline
        Stripped-envelope SNe & $(2.2^{+0.8}_{-0.6})\times10^{-5}$ & \cite{pessi25}  \\
        Type IIb SNe & $(0.8^{+0.6}_{-0.4})\times10^{-5}$ & \cite{pessi25} \\
        Fast Type IIb SNe & $f\times(0.8^{+0.6}_{-0.4})\times10^{-5}$ & \cite{pessi25,ho23}\\
    \end{tabular}
    \end{ruledtabular}
\end{table}

\subsection{Putting it all together}

\begin{figure}
    \centering
    \includegraphics[width=\columnwidth]{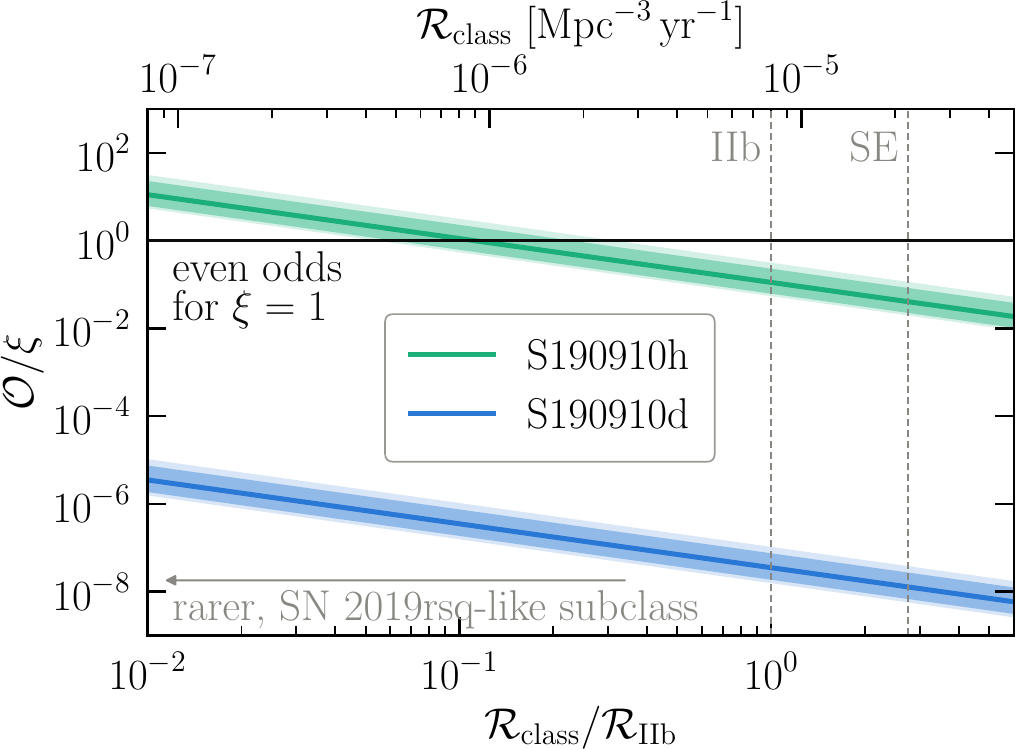} 
    \caption{Odds per $\xi$ as a function of the rate of the supernova class considered, relative to all Type IIb supernovae. Dashed lines mark all stripped-envelope (SE) and all Type IIb supernovae; rarer, SN~2019rsq-like subclasses lie to the left. The top axis gives the corresponding volumetric rate.
    Dark bands show statistical uncertainties, and light bands also include the timing systematics. We remind the reader that $\xi$ is the fraction of observed gravitational-wave events that are in fragmented SN  disks.}
    \label{fig:odds}
\end{figure}

Figure~\ref{fig:odds} shows the culmination of the calculation. The vertical axis is the coincidence odds $\mathcal{O}$ divided by $\xi$---the fraction of such gravitational-wave candidates that come from the relevant supernova class; see Eq.~\ref{eq:xi}. We remind the reader that the most optimistic scenario is that $\xi=1$, but in reality\footnote{One can quantify this; for example, there are approximately 270 Type IIb SNe within 200 Mpc each year, which is far more than the rate of low-mass gravitational-wave candidates.} it is likely $\xi\ll1$.  The horizontal axis is the volumetric rate of the supernova class that goes into the rate calculation, relative to all Type IIb supernovae (with the absolute rate shown on the top axis). For the Type IIb rate, $\mathcal{O}/\xi\approx\OxihRsq$ for S190910h and $\OxidRsq$ for S190910d.

\section{The probability of chance coincidences is high}\label{sec:chance-coincidences}
Catalogue searches that cross-match gravitational-wave alerts with samples of transients will inevitably find coincidences; whether a given coincidence is notable depends on how many are expected by chance. We illustrate this with the search that identified our case study.

Here, we aim to reproduce~\citeauthor{yang26}'s catalogue search, and their assessment of how likely the S190910d--S190910h--SN~2019rsq configuration is to have arisen by chance, following the procedure described in their Methods Section. We match public gravitational-wave alerts from O3 to O4b with at least a 1\% low-latency probability of being a low-mass source (binary neutron star, neutron star-black hole, or mass-gap) to spectroscopically classified stripped-envelope supernovae in the ZTF BTS~\cite{ZTFBTS1,ZTFBTS2,ZTFBTS3}. A match requires the supernova to lie within the 90\% credible sky region and, as stated in their Methods, to peak between 10 and 30 rest-frame days after the gravitational-wave trigger. Their search in fact used narrower windows that depend on the supernova subtype: 20--30\,d for Type IIb, 15--25\,d for Type Ib, 10--15\,d for Type Ic, and 10--20\,d for Type Ic-BL (S.~Yang, private communication). We report results for both. From the resulting triplet, \citeauthor{yang26} estimate a probability of $7.6\times10^{-5}$ that two unrelated gravitational-wave candidates are this close in time and overlap in three dimensions, which they describe as a pairwise null probability rather than a catalogue-wide significance. They also estimate probabilities of $\approx0.35$ (Type IIb) and $\approx0.69$ (all stripped-envelope) that an unrelated supernova falls within the overlap volume and time window. 
  
In repeating the search with the stated criteria, we identify a new set of candidates: the Type Ic-BL supernova SN~2025tt with \emph{three} gravitational-wave events, GW241230\_233618, GW241231\_054133 and GW250101\_011205. We use their GWTC-5.0 names because all three are confident detections in the LVK catalogue~\cite{GWTC5}. The three gravitational-wave events are separated by only 6.1 and 19.5\, hours, and SN~2025tt lies within the low-latency 90\% credible sky region of each event and peaks $\approx29$--30 rest-frame days after each trigger. 
SN~2025tt therefore passes the selection criteria stated by~\citeauthor{yang26}, which do not, on their own, single out SN~2019rsq; it is excluded only by the 10--20\,d window for Type Ic-BL supernovae used in their search. \citeauthor{yang26} identify the S241230ev--S250101k pair in their Supplementary Information. 

The association is, in any case, unphysical. The three events are binary black holes with component masses between $\approx7$ and $\approx70\,M_\odot$ at luminosity distances of 0.9--3.2\,Gpc~\cite{GWTC5}, whereas SN~2025tt is at $\approx200$\,Mpc ($z=0.045$). Moreover, ZTF non-detections deeper than the supernova's first detection, taken one to five days after the last gravitational-wave event, show that it exploded after all three triggers. Placing the explosion at the time of the gravitational-wave events would require a rise time of $\approx30$\,days, twice the mean for Type Ic-BL supernovae quoted by~\citeauthor{yang26}. The distance check of~\citeauthor{yang26} would also reject this quadruplet; however, because it is applied after the search, it is not reflected in the quoted chance probabilities.

\subsection{The supernova and gravitational-wave samples}
We use the same criteria as~\citeauthor{yang26}, searching the ZTF BTS database~\cite{ZTFBTS1,ZTFBTS2,ZTFBTS3} (as of 2026 November 10), choosing a time window between 2019-04-01 and 2025-02-27, and selecting only supernovae that can be reasonably thought of as `stripped envelope' (Types Ib, Ic, IIb, Ic-BL, Ib/c, Ib-pec, Ic-pec, Ibn, Icn, and SLSN-I). This returns 601 supernova candidates, of which 107 are Type IIb. 

We access public gravitational-wave triggers through the \textsc{GraceDB} python API~\cite{GraceDB}, which results in 248 non-retracted public super-events between the start of the third observing run (O3) and the second part of the fourth observing run (O4b). We reproduce~\citeauthor{yang26}'s 43 downsampled events as follows. We retain only events whose latest \textsc{GraceDB} notice gives \texttt{BNS}, \texttt{NSBH}, or \texttt{MassGap} classification~\cite{chaudhary24} as probability $\ge1\%$ (and excluding \texttt{HasMassGap}), which yields 44 events, and then assume either S230920ap or S230518h is removed. The former was promoted to `significant' only through an external coincidence, and the latter occurred during an engineering run before the official start of science observing in O4.

Following~\citeauthor{yang26}, we resample \textsc{Bayestar}~\cite{bayestar} maps to $\texttt{NSIDE}=256$ and renormalise, and perform spatial matching with supernovae first, and then temporal matching. In particular, we select pairs for which the supernova sky pixel is within the downsampled 90\% gravitational-wave sky localisation region, and has a rest-frame time difference between 10 and 30 d. This yields 36 (37) supernova--gravitational-wave pairs involving 16 (17) gravitational-wave events and 30 (31) supernovae if S230920ap (S230518h) is removed. With the subtype-dependent windows of their search, the same procedure yields ten pairs involving seven gravitational-wave events and eight supernovae, whichever of S230920ap and S230518h is removed, compared with the eight pairs and six supernovae found by~\citeauthor{yang26} (S.~Yang, private communication).

\subsection{There are many chance gravitational-wave--supernova pairs}
We can calculate the expected number of chance supernova--gravitational-wave pairs in our sample as
\begin{align}
    N_{\rm chance}=\sum_iN_{{\rm SN},i}f_{{\rm sky},i}.\label{eq:chance}
\end{align}
Here, $N_{{\rm SN},i}$ is the number of supernovae anywhere on the sky in our sample\footnote{Note we do not account here for ZTF's survey visibility. In other words, Equation~\ref{eq:chance} assumes supernovae are spread uniformly over the sky, but ZTF only covers part of the sky. The correct equation would account for ZTF's footprint that covers each gravitational-wave candidate's 90\% region, but event-by-event correction causes each to go up or down, and we do not anticipate this would provide an overall bias.} that peak within the timing window after the $i^{\rm th}$ event, and $f_{{\rm sky},i}$ is the fraction of pixels inside that event's 90\% sky-localisation region (as the pixels are equal area, this is the fraction of the sky). This calculation yields $\approx31$ expected chance pairs (30.8 if S230920ap is removed, and 31.5 if S230518h is removed), consistent with the 36 (37) pairs we find. With the subtype-dependent windows, the expected number falls to 9.5 (9.6), again consistent with the ten pairs we find. The remaining difference from the eight pairs found by~\citeauthor{yang26} may arise from differences in the gravitational-wave sample and from revisions to the BTS classifications (S.~Yang, private communication).

We next downselect by choosing only supernovae that are matched to two or more gravitational-wave candidate events (although we note the disk fragmentation model does not impose a minimum number of gravitational-wave events per supernova), which yields six supernovae with the stated criteria. We list these in Table~\ref{tab:multi_matched}. Only two remain (the top two rows of Table~\ref{tab:multi_matched}) when we further downselect to enforce $\Delta t_{\rm GW}\le5$ d, again following~\citeauthor{yang26}; SN~2019rsq is the supernova identified in that work, and SN~2025tt is not. With the subtype-dependent windows, only SN~2019rsq and SN~2019sjx are paired with two candidates, and only SN~2019rsq with two candidates separated by less than five days, in agreement with~\citeauthor{yang26}.

\begin{table}
    \caption{Supernovae paired with two or more gravitational-wave candidates in our reconstruction of the~\citeauthor{yang26} sample. Each pairing requires the supernova to lie within the gravitational-wave 90\% credible sky region and to peak 10--30 rest-frame days after the trigger, as stated by~\citeauthor{yang26}; with the subtype-dependent windows used in their search, only SN~2019rsq and SN~2019sjx remain. Here, $\Delta t_{\rm GW}$ is the time between the two gravitational-wave candidates (GW-A and GW-B); only the two systems above the horizontal line have $\Delta t_{\rm GW}<5$\,d, the close-pair criterion of~\citeauthor{yang26}.}
    \label{tab:multi_matched}
    \begin{ruledtabular}
    \begin{tabular}{llllc}
        Supernova & Type & GW-A & GW-B & $\Delta t_{\rm GW}$ [d] \\
        \hline
        SN~2019rsq & IIb   & S190910d  & S190910h  & 0.29 \\
        SN~2025tt\footnote{S241231bg (GW241231\_054133), which occurred between S241230ev and S250101k, also passes the sky and timing criteria for SN~2025tt, but is not in our reconstructed sample: its latest notice assigns zero probability to the \textsc{BNS}, \textsc{NSBH} and \textsc{mass-gap} classes. It enters the sample only if earlier notices are used (its second Preliminary notice gave $p_{\rm NSBH}\approx0.10$), in which case SN~2025tt is paired with all three candidates.}
  & Ic-BL & S241230ev & S250101k  & 1.07 \\
        \hline
        SN~2019sjx & Ib    & S190923y  & S190930t  & 7.07 \\
        SN~2019smb & Ic    & S190923y  & S190930t  & 7.07 \\
        SN~2019pqo & IIb   & S190901ap & S190910h  & 8.37 \\
        SN~2019qwo & Ib    & S190901ap & S190910h  & 8.37 \\
    \end{tabular}
    \end{ruledtabular}
\end{table}
Table~\ref{tab:multi_matched} also shows that, as well as being paired with SN~2019rsq, S190910h is paired, together with a second candidate, S190901ap, with the Type IIb SN~2019pqo and the Type Ib SN~2019qwo, a point we return to below.

\citeauthor{yang26} next test whether the luminosity distances of the paired gravitational-wave candidates are consistent with each other and with that of the supernova. In principle this is the right thing to check, but their common-distance construction multiplies the two gravitational-wave distance likelihoods, which presupposes a common source and so cannot test whether one exists. The appropriate calculation is the Bayesian overlap integral of Section~\ref{sec:overlap}. Moreover, distance consistency does little to single out SN~2019rsq: S190910h paired with SN~2019qfi (Type Ic-BL) or SN~2019qwo (Type Ib) passes~\citeauthor{yang26}'s check comparably well, and the corresponding overlap integrals, $\ln\mathcal{I}_{\Omega,d_L}\approx2.8$ and $\lnIhOmegaQwo$, are comparable to the $\lnIhOmega$ we find for SN~2019rsq.\footnote{The value for SN~2019qfi is a Savage--Dickey estimate from our \allsky{} posterior; that for SN~2019qwo comes from a dedicated \SNfixed{} parameter-estimation run.} Neither of these supernovae lies within the 90\% sky region of S190910d, however, so SN~2019rsq remains the only supernova paired with both candidates.

SN~2019qwo is, however, paired with a different gravitational-wave candidate pair: S190901ap and S190910h (Table~\ref{tab:multi_matched}). S190901ap is a low-latency binary neutron star candidate observed by LIGO-Livingston and Virgo, which we analyse in the same way as S190910h (see Appendix~\ref{sec:pe_ap} for details).\footnote{S190901ap is itself a marginal candidate with a network matched-filter signal-to-noise ratio of $\snrap$, which is almost entirely from LIGO-Livingston, with signal-to-noise ratio in that detector of \snrapL{} cf. \snrapV{} in Virgo.} Fixing the sky position to that of SN~2019qwo and drawing the luminosity distance uniformly from 182--230\,Mpc (corresponding to the quoted redshift and uncertainty of $z=0.045\pm0.005$), we find $\ln\mathcal{I}_{\Omega,d_L}=\lnIapOmegaQwo\pm\lnIapOmegaQwoErr$. Unlike for S190910h, the sky position contributes here: SN~2019qwo is favoured over 98\% of randomly chosen sky positions at the same distance. Both gravitational-wave candidates in the S190901ap--S190910h--SN~2019qwo triplet therefore have positive overlap integrals ($\ln\mathcal{I}_{\Omega,d_L}=\lnIapOmegaQwo$ and $\lnIhOmegaQwo$), whereas in the S190910d--S190910h--SN~2019rsq triplet, S190910d gives $\ln\mathcal{I}_{\Omega,d_L}=\lnIdOmega$. See Appendix~\ref{sec:pe_ap} for the sky and distance posterior distributions of these two gravitational-wave events comparing with the location of the supernova.

The new triplet also passes the timing criterion stated by~\citeauthor{yang26}, with SN~2019qwo peaking 27.3 and 19.3 rest-frame days after S190901ap and S190910h, respectively, although S190901ap falls outside the 15--25\,d window for Type Ib supernovae used in their search. That criterion constrains only the time between each trigger and the supernova peak, however, not the time of the explosion. We estimate the explosion epoch by fitting the ZTF photometry of SN~2019qwo, including its deep pre-discovery non-detections, with two rise templates that bracket stripped-envelope light curves: a $^{56}$Ni-powered \citeauthor{arnett82}~\cite{arnett82} light curve, which is broad near peak, and a steeper rise with flux $\propto(t-t_{\rm exp})^2$ (see Appendix~\ref{sec:qwo_explosion} for details). Across both templates, and for either a flat rise-time prior or one centred on the mean Type Ib rise time quoted by \citeauthor{yang26}, the explosion occurred at MJD~$\approx58726$--58734. S190910h (MJD~58736.4) follows the explosion with probability 0.85--1.0, but S190901ap (MJD~58728.0) occurs at about the time of the explosion, following it with a probability between $\approx0$ and $\approx0.6$, depending on the template. For both candidates to follow the explosion, S190910h must therefore arrive at least $\approx8$ rest-frame days after core collapse, well beyond the hour-to-day delays of the prompt channel, and so would require the slower few-body scattering channel.

Nonetheless, under the stated criteria the triplet is excluded from~\citeauthor{yang26}'s search only because the two gravitational-wave candidates are 8.4\,days apart, beyond their 5-day close-pair threshold; under their subtype-dependent windows, the Type Ib window excludes it as well.
The S190901ap--S190910h--SN~2019qwo triplet is thus more consistent than SN~2019rsq in three dimensions, but less so in time. Which supernova is singled out depends on the order and thresholds of a sequence of cuts, which is why the spatial and temporal evidence should be combined in a single odds calculation, as in Section~\ref{sec:odds}.

\subsection{The probability of chance gravitational-wave pairs is also high}
A criterion used in the previous section is the probability of two gravitational-wave events appearing close to one another. \citeauthor{yang26} calculate the expectation numbers for this with Monte Carlo simulations; however, it can be done almost fully analytically.

First, we consider the probability that two random event times fall close to one another. If we draw two times independently and uniformly over a time $T$, their separation is $\tau =|t_1-t_2|$. The chance they fall within a fixed separation $\tau_\mathrm{ref}$ of each other is
\begin{align}
    p(\tau<\tau_\mathrm{ref})=\int_0^{\tau_\mathrm{ref}}\frac{2\left(T-\tau \right)}{T^2}d\tau\approx\frac{2\tau_\mathrm{ref}}{T}.
\end{align}
We take the time between the start of O3 and end of O4b to be $T\approx2130$ d. If we consider $\tau_\mathrm{ref}=7.1$ hr (the separation between S190910h and S190910d), then $p(\tau<7.1\,{\rm hr})\approx2.8\times10^{-4}$. 

As the arrival times are independent of sky position, we can multiply this by the fraction $f$ of all pairs $N(N-1)/2$ that pass the spatial cut. For our reconstructed 43 events from the previous subsection, $f=0.31$ (0.32), implying the per-pair probability is $p_{2\rm GW}=8.7\times10^{-5}$ ($8.8\times10^{-5}$), which agrees with the pairwise value of $7.6\times10^{-5}$ from~\citeauthor{yang26}. 
On the other hand, while the total span of time from the beginning to the end of all considered observing runs is 2130 days, only 860 of those were spent observing, which gives $p(\tau<7.1\,{\rm hr})\approx6.9\times10^{-4}$ and $p_{2\rm GW}\approx2.1\times10^{-4}$.

The above probabilities are for a single pair, but with 43 events we have 903 pairs. The expected number of chance pairs this close is therefore $p_{2\rm GW}\times903\approx0.2$, implying the probability of getting at least one pair is $1-\exp(-0.2)\approx18\%$. In other words, the chance of such a search finding at least one gravitational-wave pair this close in time, and overlapping in three-dimensional volume, is about one in five. The short separation of S190910d and S190910h is not, however, independent evidence for an association: if each gravitational-wave event follows core collapse by hours to days, as in the disk-fragmentation model, any two associated events are separated by hours to days, and this is already captured by the timing overlap of each event with the supernova (Section~\ref{sec:timing}).

Finally, if we follow~\citeauthor{yang26} and instead choose $\tau=5$ d, the expected number of chance pairs becomes 3.3, consistent with the three such pairs they report.

\subsection{Putting it all together}
The above two subsections never ask about combining the search-level pair probabilities with the probability for a supernova--gravitational-wave coincidence. 

\citeauthor{yang26} estimate that the probability that an unrelated supernova falls within the overlap volume and time window of the S190910d--S190910h pair is $\approx0.35$ for Type IIb and $\approx0.69$ for all stripped-envelope supernovae. The probability that a search like theirs produces a supernova--gravitational-wave-pair triplet like this one by chance is therefore $\approx0.18\times(0.35$--$0.69)\approx6$--$12\%$. Indeed, with the criteria stated by~\citeauthor{yang26}, our reproduction of their sample contains a second such triplet, SN~2025tt with S241230ev and S250101k (Table~\ref{tab:multi_matched}).

We reiterate that the aforequoted probability of $\approx6$--$12\%$ is not the probability that the association is real. It is a false-alarm probability, i.e., a $p$-value: the probability that unrelated events produce, somewhere in the search, a configuration at least as striking as this one---a gravitational-wave pair at least as close in time and overlapping in volume, with a supernova in their overlap region. Roughly one in ten independent searches like that of~\citeauthor{yang26} would therefore find a triplet like SN~2019rsq, even if no gravitational-wave candidate ever originated in a supernova. This probability accounts for the number of gravitational-wave pairs and supernovae in the search, and its upper value uses the parent stripped-envelope population rather than the Type IIb subclass to which SN 2019rsq belongs. It includes no trials factor for the choice of search thresholds, which would only increase it.

\section{What would it take for a confident association?}\label{sec:what_would_it_take}
We can now ask the following question: given we know the rates of supernovae, what overlap is required to confidently associate any given gravitational-wave candidate with a supernova? We define `confident' (`very confident') to mean $\mathcal{O}\ge10$ (100), but quote results as $\mathcal{O}/\xi$, leaving $\xi$ as a free parameter (although, as discussed in Section~\ref{sec:odds}, we expect $\xi\ll1$).

We begin with the three-dimensional overlap integral of Equation~\ref{eq:3Doverlap}. Writing out the two evidences,
\begin{align}
    \mathcal{Z}_\allsky &= \int\mathcal{L}(\Omega,d_L)\,\pi_\allsky(\Omega,d_L)\,d\Omega\,dd_L,\\
    \mathcal{Z}_\SNfixed &= \int\mathcal{L}(\Omega_{\rm SN},d_L)\,\pi_\SNfixed(d_L)\,dd_L,\label{eq:Z_SN}
\end{align}
where the likelihood $\mathcal{L}$ is marginalised over all other parameters, whose priors are identical in the two models. Using Bayes' theorem for the \allsky{} posterior, $p(\Omega,d_L)=\mathcal{L}\,\pi_\allsky/\mathcal{Z}_\allsky$, to eliminate the likelihood from Equation~\ref{eq:Z_SN} gives the Savage--Dickey form
\begin{align}
    \I_{\Omega,d_L}=\int\frac{p(\Omega_{\rm SN},d_L)}{\pi_\allsky(\Omega_{\rm SN},d_L)}\,\pi_\SNfixed(d_L)\,dd_L.
\end{align}
The \allsky{} prior is uniform in comoving volume and source-frame time,
\begin{align}
    \pi_\allsky(\Omega,d_L)=\frac{1}{V_{\rm eff}}\frac{1}{1+z}\frac{d^2V_c}{d\Omega\,dd_L},
\end{align}
where $V_{\rm eff}$ is the integral of the numerator over the prior range. Defining the posterior density per unit effective volume,
\begin{align}
    p_V(\Omega,d_L)=p(\Omega,d_L)\left[\frac{1}{1+z}\frac{d^2V_c}{d\Omega\,dd_L}\right]^{-1},
\end{align}
gives $p/\pi_\allsky=V_{\rm eff}\,p_V$, and hence
\begin{align}
    \I_{\Omega,d_L}&=V_{\rm eff}\,\bar{p}_V,\\ 
    \bar{p}_V&\equiv\int p_V(\Omega_{\rm SN},d_L)\,\pi_\SNfixed(d_L)\,dd_L,\label{eq:I_and_pV}
\end{align}
the posterior density per unit volume along the supernova's line of sight, averaged over its distance prior. The $\bar{p}_V$ term has units of (volume)$^{-1}$, implying $1/\bar{p}_V$ should be thought of as an effective gravitational-wave localisation volume. 

Substituting Equation~\ref{eq:I_and_pV} into Equation~\ref{eq:overlap} with $\R_{\rm EM}=\R_{\rm class}V_{\rm eff}$, the prior volume cancels:
\begin{align}
    \mathcal{O}=\frac{\xi}{\R_{\rm EM}}\,\I_t\,\I_{\Omega,d_L}=\frac{\xi\,\I_t\,\bar{p}_V}{\R_{\rm class}}.\label{eq:O_pV}
\end{align}
The odds are therefore $\xi$ divided by the number of supernovae of that class expected by chance inside the posterior localisation volume $1/\bar{p}_V$, during a time given by $1/\mathcal{I}_t$. 

\begin{figure}
    \centering
    \includegraphics[width=\columnwidth]{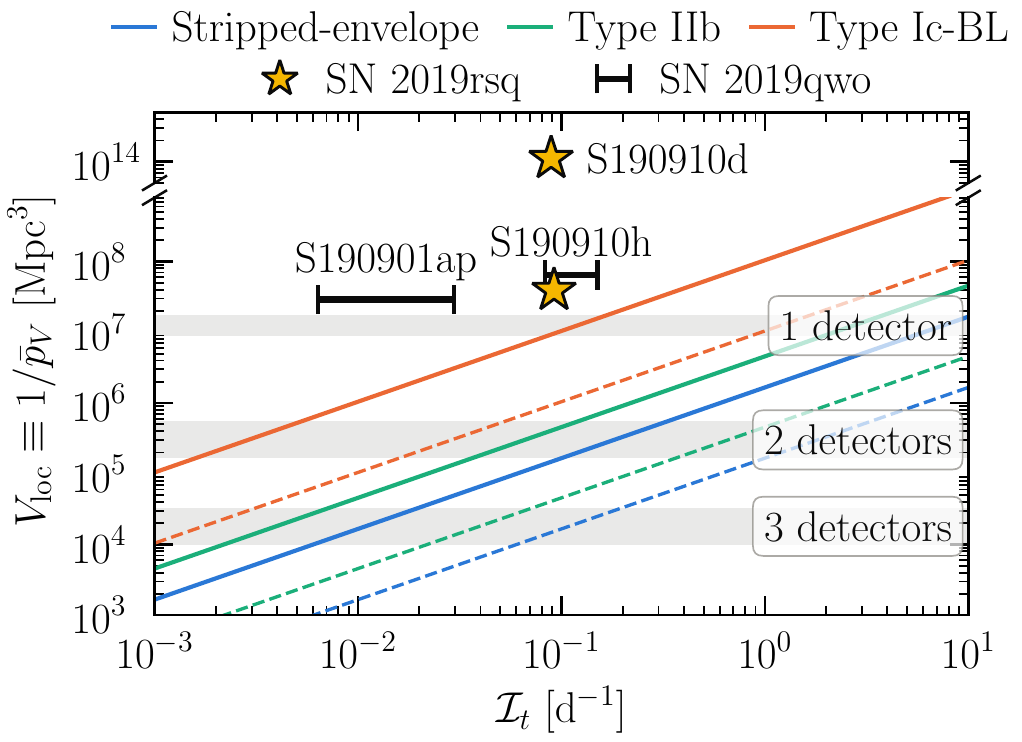}
    \caption{Requirements for a confident association. The axes are the timing overlap $\I_t$ and the effective localisation volume $1/\bar p_V$. Coloured lines mark $\mathcal{O}/\xi=10$ (solid) and 100 (dashed) for stripped-envelope, Type IIb and Type Ic-BL supernovae. Pairs below and to the right of a line exceed that threshold. Grey bands show typical one-, two- and three-detector localisations of a source at 140\,Mpc. Gold stars mark the two pairs proposed by~\citeauthor{yang26}, S190910h and S190910d with SN~2019rsq. Horizontal bars mark S190910h and S190901ap with SN~2019qwo allowing a delay of 0--2\,d between the explosion and the onset of optical emission.}
    \label{fig:confident}
\end{figure}

For representative values, Equation~\ref{eq:O_pV} becomes
\begin{align}
    \frac{\mathcal{O}}{\xi}\approx37\left(\frac{\I_t}{0.1\,{\rm d}^{-1}}\right)\left(\frac{\R_{\rm class}}{10^{-5}\,{\rm Mpc^{-3}\,yr^{-1}}}\right)^{-1}\left(\frac{1/\bar p_V}{10^{5}\,{\rm Mpc}^3}\right)^{-1},\label{eq:O_scaling}
\end{align}
which can be evaluated for any proposed association. A timing overlap of $0.1\,{\rm d}^{-1}$ is typical of an explosion epoch inferred from the rise time alone, and $10^5\,{\rm Mpc}^3$ lies between typical two- and three-detector localisations of a source at 140\,Mpc (see Figure~\ref{fig:confident}). For S190910h and SN~2019rsq, Equation~\ref{eq:O_scaling} gives $\mathcal{O}/\xi\approx\OxihRsq$. Appendix~\ref{sec:appendix_odds} shows how to compute Equation~\ref{eq:O_scaling} from public data. 

Figure~\ref{fig:confident} shows the effective localisation volume $1/\bar{p}_V$ as a function of the timing overlap integral $\mathcal{I}_t$. From Equation~\ref{eq:O_pV}, contours of constant $\mathcal{O}/\xi$ are straight lines in this plane; we show $\mathcal{O}/\xi=10$ (100) as solid (dashed) lines, using the volumetric rates~\cite{pessi25} of all stripped-envelope (blue), Type IIb (green) and Type Ic-BL (orange) supernovae. The timing overlap is $\approx0.1\,{\rm d}^{-1}$ when the explosion epoch is inferred from the rise time alone, as for SN~2019rsq, rising to $\approx0.3\,{\rm d}^{-1}$ for an explosion timed to $\pm1$\,d, and to several per day only if the explosion is timed to within hours (for example, through shock-cooling emission) and the merger follows within a similar time.

Every candidate pair considered here lies well above the thresholds. For the Type IIb rate, S190910h with SN~2019rsq would need a localisation $\sim100$ times smaller to reach $\mathcal{O}/\xi=10$, and S190910d a localisation $\sim10^8$ times smaller; the latter's $1/\bar p_V$ exceeds even its entire prior volume, since $\I_{\Omega,d_L}<1$. SN~2019qwo is a Type Ib, for which the stripped-envelope rate applies: S190910h is $\sim300$ times too poorly localised, while S190901ap almost certainly precedes the explosion. 
The other proposed associations, evaluated from public data products in Appendix~\ref{sec:appendix_odds} (Figure~\ref{fig:public_odds}), fall short of $\mathcal{O}/\xi=10$ by factors of $\approx20$--25 with our baseline timing.
More generally, for a source at 140\,Mpc (grey bands in Figure~\ref{fig:confident}), a single-detector localisation reaches $\mathcal{O}/\xi=10$ only for the rare Type Ic-BL class (solid orange line), or for Type IIb (solid green line) if the explosion is timed to within hours and the merger follows within a few hours; a two-detector localisation is marginal for Type IIb with present-day timing; and a typical three-detector localisation exceeds $\mathcal{O}/\xi=10$ for all three classes. 

We re-emphasise that the above conditions are necessary but not sufficient. Every threshold moves down in proportion to $\xi$, which is likely $\ll1$. The odds also assume the gravitational-wave candidate is astrophysical; for sub-threshold candidates the probability of association is further reduced by $p_{\rm astro}$. Finally, the supernova class must be chosen before the data are examined: selecting a rare subclass because the candidate supernova belongs to it is itself a look-elsewhere effect.

\section{Conclusion}\label{sec:conclusion}
We present a framework for assessing proposed associations between gravitational-wave candidates and supernovae: the Bayesian odds of association, which combine the three-dimensional localisation overlap, the timing overlap, and the volumetric rate of the supernova class, together with the probability that a catalogue search produces such a coincidence by chance. As a case study, we test the claim of~\citeauthor{yang26} that the sub-threshold gravitational-wave candidates S190910d and S190910h both originate in a fragmenting disk around the Type IIb supernova SN~2019rsq. Using our own parameter estimation from the public data, and remaining agnostic about the physical mechanism, we calculate the Bayesian odds of association for each candidate. Even if every such gravitational-wave candidate originated in a supernova of this class ($\xi=1$), and with a timing overlap we regard as optimistic, the odds for S190910h are $\approx\OxihRsq$, for S190910d are $\approx\OxidRsq$, and the probability that both are associated is $<\PbothRsq$. In reality, we anticipate $\xi\ll1$, implying these quoted odds are potentially much smaller. A catalogue search like the one that identified this system also has an $\approx20\%$ probability of finding a gravitational-wave pair as close as S190910d and S190910h by chance, and an $\approx6$--$12\%$ probability of also finding a supernova in their overlap region.
 
The odds of association reduce to $\xi$ divided by the number of supernovae of the relevant class expected by chance within the gravitational-wave localisation volume and timing window (Equations~\ref{eq:O_pV} and~\ref{eq:O_scaling}). A confident association therefore requires a well-localised signal: S190910h would need a localisation $\sim100$ times smaller, and S190910d one $\sim10^8$ times smaller. More generally, for a source at $\sim140$\,Mpc, only a typical three-detector localisation reaches $\mathcal{O}/\xi=10$ for all of the supernova classes considered here, and even then the association holds only if $\xi$ is not small.

The same calculation, using only public data products, gives similarly low odds for other proposed associations (Appendix~\ref{sec:appendix_odds}): $\mathcal{O}/\xi\approx0.4$ for AT~2025ulz and S250818k~\cite{kasliwal25}, and $\approx0.5$ for SN~2025adtq and S251112cm~\cite{hall26}. Each localisation volume and timing window is therefore expected to contain two to three unrelated Type IIb supernovae by chance. Even the most generous timing assumptions raise the odds for AT~2025ulz only to $\mathcal{O}/\xi\approx2$, well short of the $\mathcal{O}\geq10$ needed for a confident association.

Based on these results, we recommend that future claims of gravitational-wave--supernova associations:
\begin{enumerate}
    \item compute the three-dimensional overlap from parameter estimation with priors broad enough for the candidate, rather than testing whether the supernova falls within a credible region of a public sky map; for S190910d, both the low-latency and the public full parameter-estimation maps overstate the odds by a factor of $\approx3\times10^5$ (Appendix~\ref{sec:appendix_odds});
    \item fix the supernova class, and the expected collapse-to-merger delay, before the data are examined;
    \item for catalogue searches, report the expected number of chance matches;
    \item combine the spatial, temporal and rate information into a single odds, multiplied by $p_{\rm astro}$ for sub-threshold candidates, and state the assumed value of $\xi$.
\end{enumerate}

A confident gravitational-wave--supernova association would be a landmark discovery, and the requirements identified here are within reach: three-detector localisations of nearby sources, combined with explosion epochs timed to within hours through early shock-cooling or ultraviolet observations, would give $\mathcal{O}/\xi\gg10$ for a genuine association. More broadly, the same calculation applies to any proposed association between a gravitational-wave candidate and a class of transient with a known volumetric rate, and can be evaluated from public data products before such an association is claimed.

\acknowledgments
We thank Sheng Yang for sharing the search code used in~\citeauthor{yang26} and for clarifying the timing windows used in that work.
This work was supported through Australian Research Council (ARC) Centre of Excellence CE230100016, Discovery Projects DP220101610 and DP230103088, and LIEF Project LE210100002. NS acknowledges support from the Kavli Foundation. FHP is supported by a Forrest Research Foundation Fellowship. 
We use Claude (Anthropic) for code generation, script optimisation and debugging, and text massaging.
This work was performed on the OzSTAR national facility at Swinburne University of Technology. The OzSTAR program receives funding in part from the Astronomy National Collaborative Research Infrastructure Strategy (NCRIS) allocation provided by the Australian Government, and from the Victorian Higher Education State Investment Fund (VHESIF) provided by the Victorian Government. 
This research has made use of data or software obtained from the Gravitational Wave Open Science Center (gwosc.org), a service of the LIGO Scientific Collaboration, the Virgo Collaboration, and KAGRA. This material is based upon work supported by NSF's LIGO Laboratory which is a major facility fully funded by the National Science Foundation, as well as the Science and Technology Facilities Council (STFC) of the United Kingdom, the Max-Planck-Society (MPS), and the State of Niedersachsen/Germany for support of the construction of Advanced LIGO and construction and operation of the GEO600 detector. Additional support for Advanced LIGO was provided by the Australian Research Council. Virgo is funded, through the European Gravitational Observatory (EGO), by the French Centre National de Recherche Scientifique (CNRS), the Italian Istituto Nazionale di Fisica Nucleare (INFN) and the Dutch Nikhef, with contributions by institutions from Belgium, Germany, Greece, Hungary, Ireland, Japan, Monaco, Poland, Portugal, Spain. KAGRA is supported by Ministry of Education, Culture, Sports, Science and Technology (MEXT), Japan Society for the Promotion of Science (JSPS) in Japan; National Research Foundation (NRF) and Ministry of Science and ICT (MSIT) in Korea; Academia Sinica (AS) and National Science and Technology Council (NSTC) in Taiwan.

\appendix

\section{Gravitational-Wave Parameter Estimation}

\subsection{S190910d}\label{sec:pe_d}
The candidate S190910d is interesting in its own right. We perform parameter estimation as detailed in the body of the paper, and present additional posterior distributions here and direct comparisons with Refs.~\cite{olsen22,IASPosteriors}. 

First, to test whether the signal is coherent across the detector network, we repeat the \allsky{} analysis for each detector individually, finding the signal-to-noise Bayes factor $\ln\mathcal{B}_{\rm S/N}=\lnBdH$, $\lnBdL$ and $\lnBdV$ for H1, L1 and V1, respectively, compared with $\lnBSNd$ for the coherent network analysis. The corresponding Bayesian coherence ratio~\cite{BCR}, with prior odds $\alpha=1$, is $\ln{\rm BCR}=\lnBCRdOne$, $\lnBCRdHalf$ and $\lnBCRdTenth$ for single-detector glitch probabilities $\beta=1$, 0.5 and 0.1. The data therefore favour a coherent signal over incoherent noise features, although without a background study this statistic cannot be converted into a calibrated significance.

\begin{figure*}
    \centering
    \includegraphics[width=0.95\textwidth]{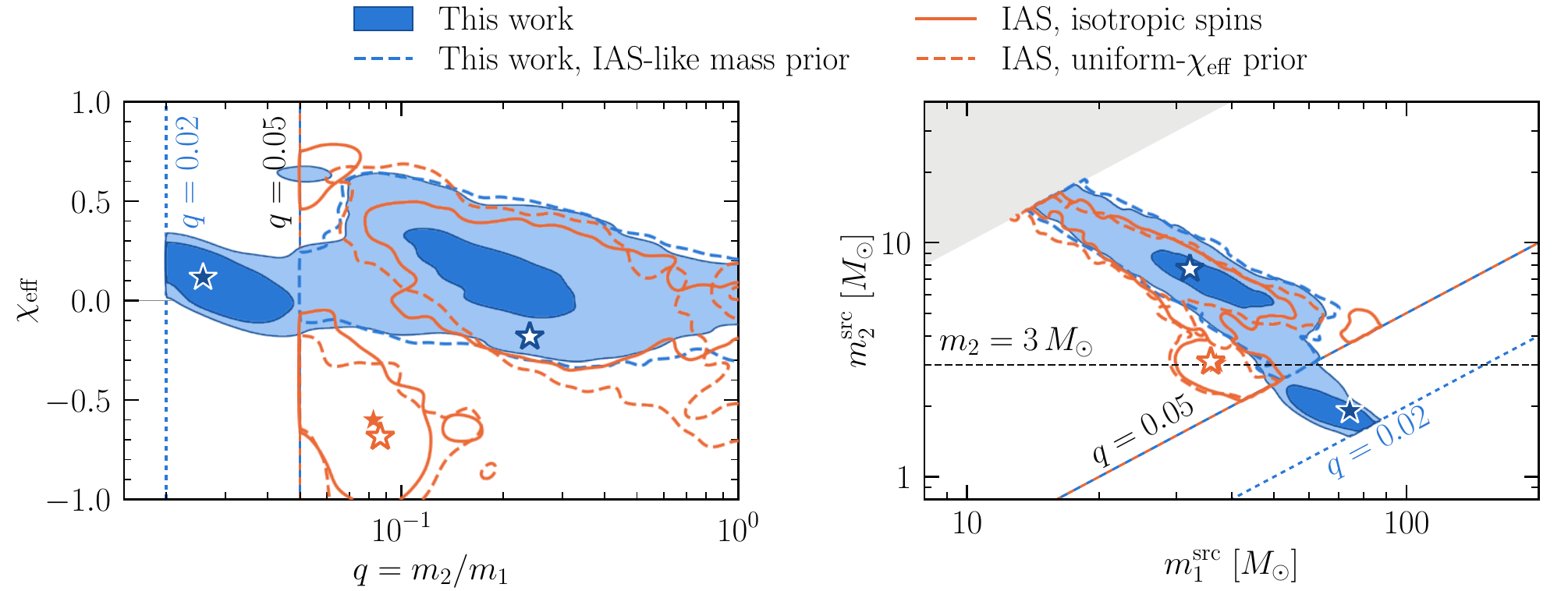}
    \caption{S190910d posteriors from this work and from the IAS re-analysis~\cite{IASPosteriors}. Left: Mass ratio and effective spin; right: source-frame component masses. Filled regions are the 50\% and 90\% credible regions of our \allsky{} run; lines are 90\% regions of our run with IAS-like mass priors ($q\geq0.05$; blue dashed) and of the IAS runs with isotropic (orange solid) and uniform-$\chi_{\rm eff}$ (orange dashed) spin priors. Dotted lines mark the mass-ratio floors of $q=0.02$ (ours) and $q=0.05$ (IAS and our IAS-like run), and maximum likelihood points for each run are marked with stars.}
    \label{fig:appendix_d}
\end{figure*}

The left-hand panel of Figure~\ref{fig:appendix_d} shows the effective spin $\chi_{\rm eff}$ against the mass ratio $q$, and the right-hand panel shows the two-dimensional source-mass posterior distributions. The dark, filled blue contours show our parameter estimation with mass ratio down to $q=0.02$ and isotropic-spin prior. This is the only simulation in the set that includes mass priors down below $q=0.05$; it recovers a low-mass-ratio mode that analyses with $q\ge0.05$ cannot access (and which carries little weight in the $q\ge0.01$ analysis of \citeauthor{yang26}). That new mode has uninteresting spins; i.e., consistent with $\chi_{\rm eff}=0$.

Interestingly, our run designed to match that of the IAS group does not recover the mode they see at negative values of $\chi_{\rm eff}$. There are a number of potential reasons for this, including the power spectral density estimation, calibration, the likelihood evaluation, and the sampler. We estimate the power spectral density from the median of 32 off-source segments immediately preceding the analysis segment, and marginalise over a spline model of the detector calibration uncertainty; the IAS analysis uses its own power spectral density estimates and does not marginalise over calibration. The likelihood is also evaluated differently: we compute it directly, with distance and time marginalisation, while the IAS uses relative binning about a reference waveform and marginalises over all extrinsic parameters. The samplers differ too: \textsc{dynesty} nested sampling here, and \textsc{cogwheel} with \textsc{zeus} for the IAS. We note that the distance prior (uniform in comoving volume and source-frame time), the waveform (\textsc{IMRPhenomXPHM}) and the data are the same in both analyses, and that, with matched mass priors, the spin prior alone cannot account for the difference, since the IAS run with isotropic spins still places about half of its posterior at $\chi_{\rm eff}<-0.5$. 

Evaluating our likelihood at the IAS samples, we find the anti-aligned mode lies $\Delta\ln\mathcal{L}\lesssim2$ below our maximum, and presumably occupies little prior volume under our priors. The maximum-likelihood samples illustrate this: ours lies at $(q,\chi_{\rm eff})=(\qMaxLd,\chiMaxLd)$ and, with IAS-like mass priors, at $(\qMaxLdIASlike,\chiMaxLdIASlike)$, whereas both IAS runs peak in the anti-aligned mode, at $(\qMaxLIASiso,\chiMaxLIASiso)$ and $(\qMaxLIASunif,\chiMaxLIASunif)$. We have not tracked down which of these differences is responsible, but note it does not affect our conclusions: our all-sky evidence moves less than $\approx0.2$ between sampler settings, and the supernova distance is excluded by both posteriors.

\subsection{S190910h}\label{sec:pe_h}
\begin{figure}
    \centering
    \includegraphics[width=\columnwidth]{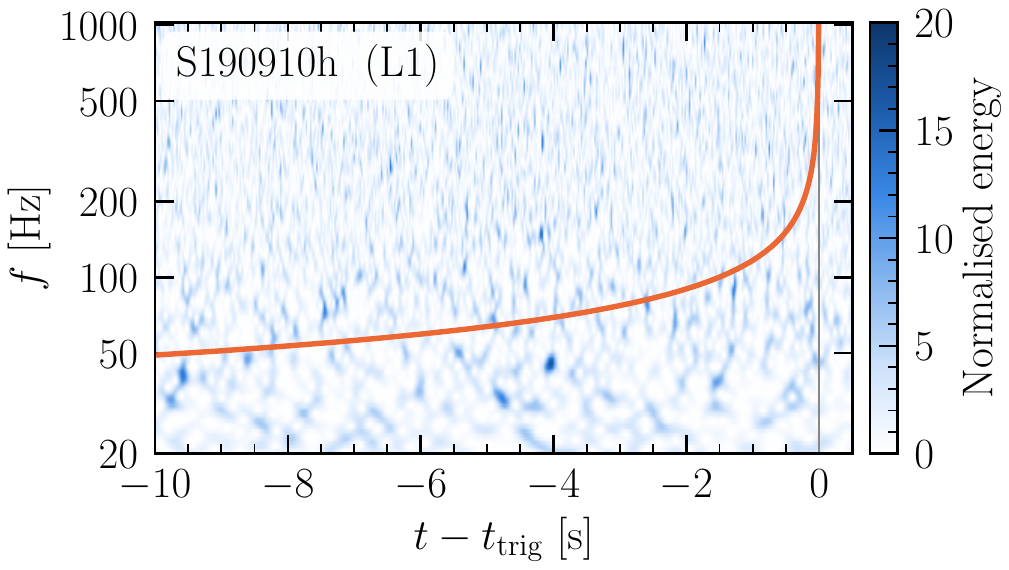}
    \caption{Normalised-energy Q-transform of whitened LIGO-Livingston data around S190910h. The orange curve is the leading-order time--frequency track of the best-fitting matched-filter template, and the vertical line marks the trigger time. There is no excess power or visible glitch in the data.}
    \label{fig:qscan_h}
\end{figure}

Gravitational-wave candidate S190910h was a single-detector observation in LIGO-Livingston. With single-detector events, it is difficult to confidently determine event significance with sub-threshold triggers. To give some semblance of confidence, in Figure~\ref{fig:qscan_h} we plot a normalised-energy Q-transform of the whitened data and overlay the best-fitting matched-filter template. This figure shows that there is no excess power or obvious glitch in the detector. That we cannot see the gravitational-wave signal is unsurprising; long-lived low-mass signals have power spread out over a long period, implying the signal cannot be seen above the background noise at any given time.

\begin{figure*}
    \centering
    \includegraphics[width=0.95\textwidth]{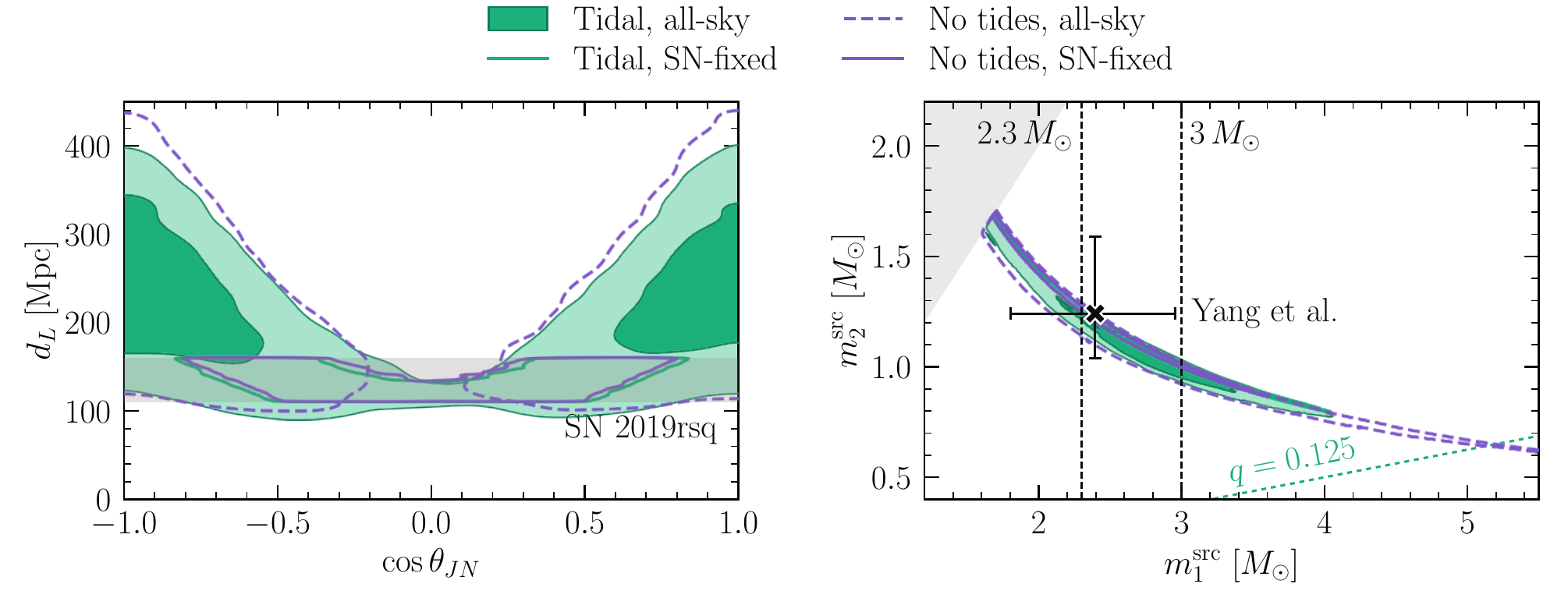}
    \caption{S190910h posteriors from our four parameter-estimation runs. (a) Luminosity distance against the cosine of the inclination angle; (b) source-frame component masses. Filled regions are the 50\% and 90\% credible regions of our \allsky{} run with the \textsc{IMRPhenomPv2\_NRTidalv2} waveform; lines are 90\% regions of the corresponding \SNfixed{} run (green solid) and of the \allsky{} (purple dashed) and \SNfixed{} (purple solid) runs with the \textsc{IMRPhenomXPHM} waveform, which has no tides. The grey band in the left panel is the 110--160~Mpc distance prior of the \SNfixed{} runs. In the right panel, vertical dashed lines mark $2.3\,M_\odot$ and $3\,M_\odot$, the dotted line is the $q=0.125$ prior floor of the tidal runs, and the cross is the \SNfixed{} estimate of~\citeauthor{yang26}, converted to the source frame (see text).}
    \label{fig:appendix_h}
\end{figure*}

We perform four separate parameter-estimation runs as detailed in the body of the text. These are \allsky{} and \SNfixed{} runs, both with and without tidal effects, where the waveforms for the latter are better calibrated for unequal mass ratios. The left panel of Figure~\ref{fig:appendix_h} shows the luminosity-distance $d_L$ posterior as a function of the system inclination angle $\theta_{JN}$, and the right panel shows the source-frame masses. These figures show our results are robust to these waveform systematics and the inclusion or not of tidal effects.  

\citeauthor{yang26} only performed parameter estimation\footnote{\citeauthor{yang26} report source-frame masses $m_1=2.47^{+0.58}_{-0.61}\,M_\odot$ and $m_2=1.28^{+0.36}_{-0.21}\,M_\odot$, but these are inconsistent with their detector-frame chirp mass, $\mathcal{M}^{\rm det}\approx1.53\,M_\odot$. We believe these are detector-frame masses instead; in the source frame they correspond to $m_1\approx2.40\,M_\odot$ and $m_2\approx1.24\,M_\odot$.} akin to our \SNfixed{} (the waveform used is not stated). The left panel of Figure~\ref{fig:appendix_h} highlights that restricting the distance to 110--160 Mpc (shaded band) removes the preference for face-on and face-off orientations, leaving the inclination close to its prior. The data alone prefer a more distant, near face-on or face-off binary: almost the entire 50\% credible region lies at $d_L>160$~Mpc and $|\cos\theta_{JN}|>0.5$ (cf. the supernova at $\approx140$~Mpc).

\subsection{S190901ap}\label{sec:pe_ap}
S190901ap was identified in low latency by the GstLAL~\cite{gstlal} pipeline in LIGO-Livingston and Virgo data, with a false-alarm rate of $7\times10^{-9}$\,Hz (0.22\,yr$^{-1}$)~\cite{S190901apGCN,GWTC2}. It was initially a single-detector candidate, with a signal-to-noise ratio above threshold only in LIGO-Livingston. Low-latency follow-up found no data-quality reason to retract it, but after offline reanalysis with additional background it was no longer significant enough for inclusion in GWTC-2~\cite{GWTC2}, and it is not discussed in GWTC-2.1~\cite{GWTC2.1}.

We analyse a 256-s data segment between 20 and 1792 Hz around the GPS trigger time 1251415879.837767. Data are taken from GWOSC~\cite{GWOSC1,GWOSC2} for both LIGO-Livingston and Virgo (LIGO-Hanford was not observing at the time). We use the \textsc{IMRPhenomPv2\_NRTidalv2} waveform~\cite{dietrich19} with the usual priors, with the luminosity distance uniform in comoving volume out to 600 Mpc for the \allsky{} run and uniform between 182 and 230 Mpc (corresponding to $z=0.045\pm0.005$) for the \SNfixed{} run. For the \SNfixed{} run, we fix the sky location to that of SN~2019qwo, which is at RA $=46.4016^\circ$ and dec $=-21.8262^\circ$.

\begin{figure*}
    \centering
    \includegraphics[width=0.95\textwidth]{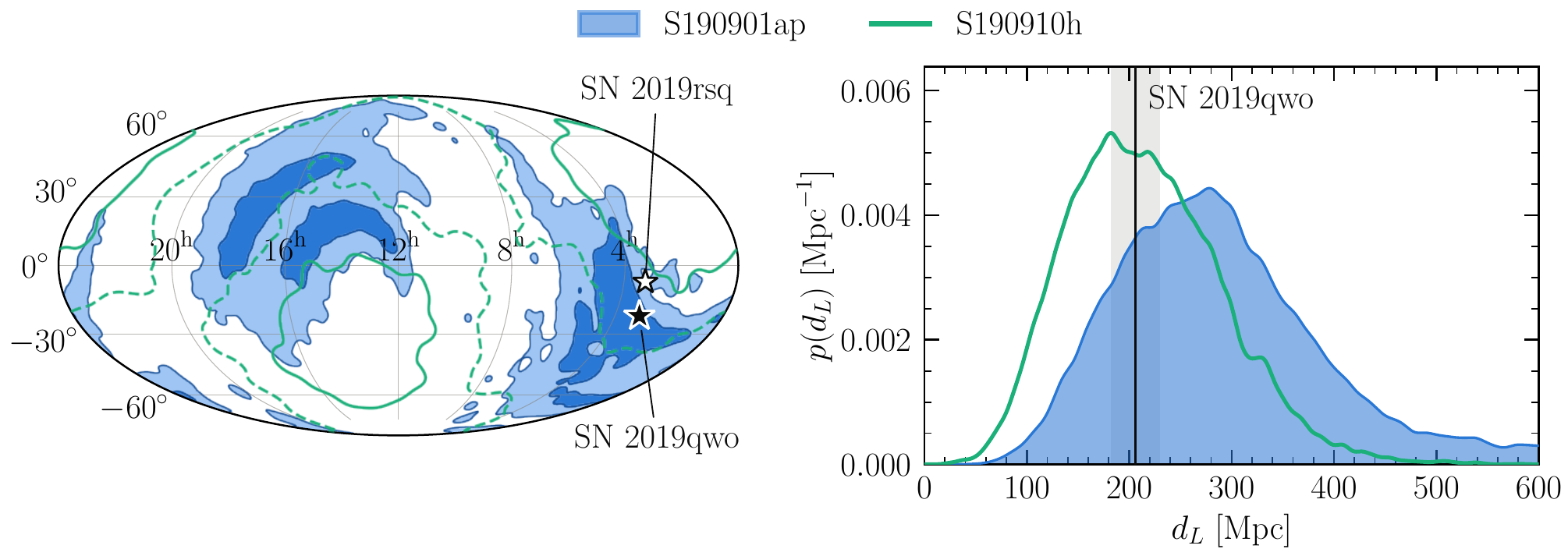}
    \caption{S190901ap and S190910h \allsky{} posteriors. Left: sky map, 50\% and 90\% credible regions for S190901ap (dark and light blue) and S190910h (green solid and dashed). The filled star marks SN~2019qwo and the open star SN~2019rsq. Right: luminosity-distance posteriors. The vertical line and grey band mark the distance of SN~2019qwo and the 182--230\,Mpc distance prior of the \SNfixed{} run.}
    \label{fig:appendix_ap_joint}
\end{figure*}

The left-hand panel of Figure~\ref{fig:appendix_ap_joint} shows the sky map for S190901ap (blue) and S190910h (green), as well as the location of SN~2019qwo. While S190901ap is a two-detector event, its low signal-to-noise ratio in Virgo ($\snrapV$, cf.\ $\snrapL$ in LIGO-Livingston) means the sky map is poorly constrained, with a 90\% credible region of $\approx17{,}000\,{\rm deg}^2$. Virgo's non-detection nevertheless disfavours directions to which it is most sensitive. Our posterior agrees well with the public \textsc{LALInference} localisation (14,753\,deg$^2$; $d_L=241\pm79$\,Mpc).

The right-hand panel of Figure~\ref{fig:appendix_ap_joint} shows the luminosity distance posterior distribution for these two events, showing clear agreement with the location of the supernova. As quoted in the body of the paper, the overlap integrals for these events with the supernova are $\ln\mathcal{I}_{\Omega,d_L}=\lnIapOmegaQwo$ and $\lnIhOmegaQwo$ for S190901ap and S190910h, respectively.

\begin{figure*}
    \centering
    \includegraphics[width=0.95\textwidth]{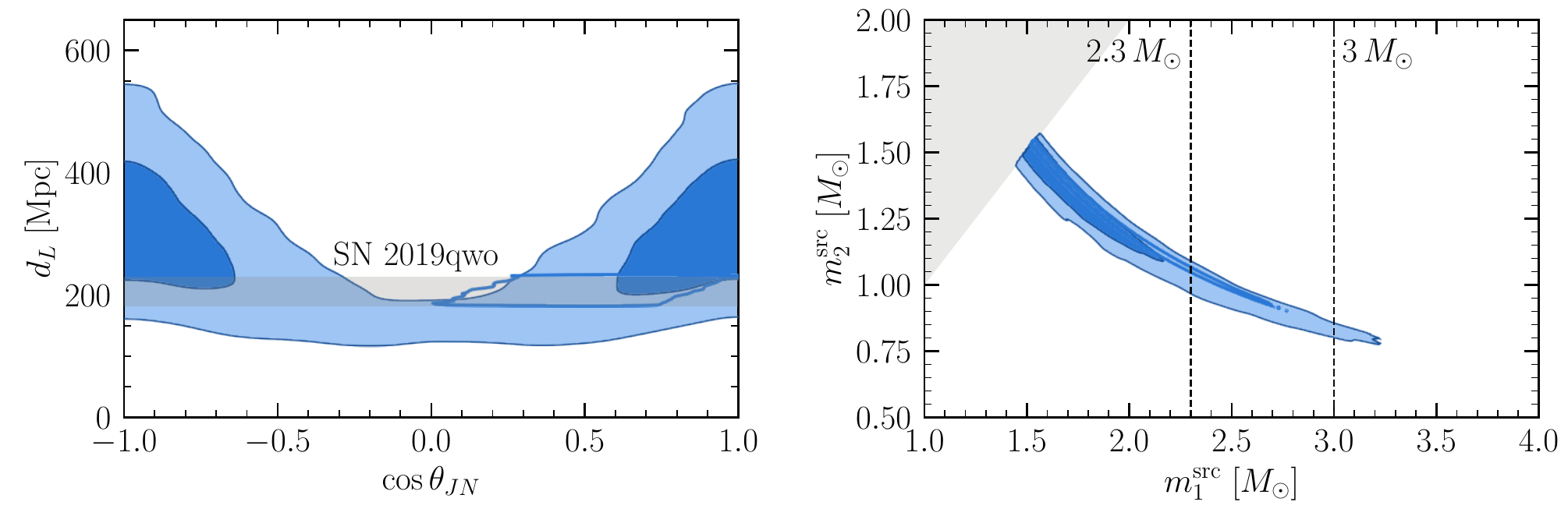}
    \caption{S190901ap posteriors. (a) Luminosity distance against the cosine of the inclination angle; (b) source-frame component masses. Filled regions are the 50\% and 90\% credible regions of the \allsky{} run, and the blue line is the 90\% region of the \SNfixed{} run at SN~2019qwo. The grey band in the left panel is the 182--230\,Mpc distance prior of the \SNfixed{} run; in the right panel, vertical dashed lines mark $2.3\,M_\odot$ and $3\,M_\odot$.}
    \label{fig:appendix_ap}
\end{figure*}

Figure~\ref{fig:appendix_ap} shows the marginalised posterior distributions for S190901ap for luminosity distance and inclination angle (left panel) and source-frame component masses (right panel). As with S190910h, restricting the distance to that of the supernova (grey band, left panel) shifts the inclination towards edge-on: the probability that $|\cos\theta_{JN}|<0.5$ rises from 0.17 to 0.37, whereas the \allsky{} posterior prefers near face-on or face-off orientations. The source-frame masses, $m_1\approx1.9\,M_\odot$ and $m_2\approx1.2\,M_\odot$, are consistent with a binary neutron star and are barely changed by the \SNfixed{} prior.

\section{Explosion epoch of SN~2019qwo}\label{sec:qwo_explosion}
\begin{figure}
    \centering
    \includegraphics[width=\columnwidth]{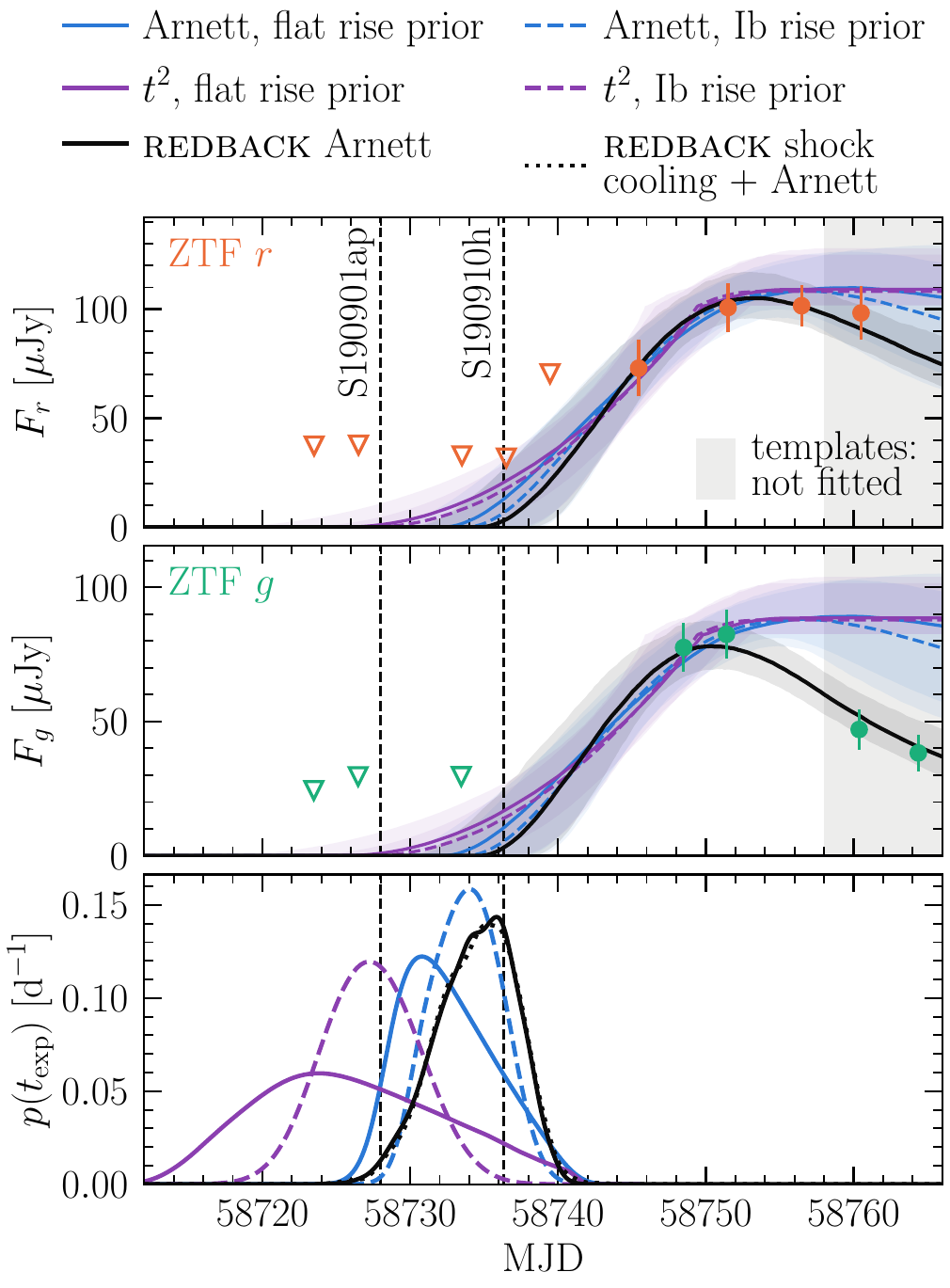}
    \caption{Top: ZTF $g$ (green) and $r$ (orange) flux densities of SN~2019qwo; open triangles are $5\sigma$ upper limits (shallow limits omitted). Curves show the median posterior predictive light curve of each fit, with shaded 90\% ranges. The light-curve templates are not fit to the grey-shaded late-time data.
    Bottom: posterior on the explosion epoch for the Arnett (blue) and $t^2$ (purple) templates, with flat (solid) or Type Ib (dashed) rise-time priors. Vertical dashed lines mark S190901ap and S190910h.}
    \label{fig:explosion_qwo}
\end{figure}

We estimate the explosion epoch of SN~2019qwo from its public ZTF alert photometry, retrieved through ALeRCE~\cite{alerce}. The data comprise eight $g$- and $r$-band detections and twelve $5\sigma$ non-detections (Figure~\ref{fig:explosion_qwo}). The first detection, at MJD~58745.46 ($r=19.24$), is already within 0.4\,mag of peak. Non-detections at MJD~58733.5 ($g>20.22$, $r>20.11$) and 58736.5 ($r>20.14$), $\approx1.1$--1.3\,mag below peak, constrain the rise.

We fit these data in two complementary ways. First, we fit a $^{56}$Ni-powered radioactive-diffusion model to the full multi-band light curve, the same class of model that \citeauthor{yang26} used to argue that SN~2019rsq could have exploded near the time of S190910d~\cite{transfit}. We use the \citeauthor{arnett82}~\cite{arnett82} model in \textsc{redback}~\cite{redback}, with a temperature-floor photosphere and blackbody spectrum. We sample with \textsc{dynesty}~\cite{speagle20} over the explosion epoch, the ejecta mass (0.5--20\,$M_\odot$), ejecta velocity (2,000--30,000\,km\,s$^{-1}$), nickel fraction ($10^{-3}$--1; all log-uniform), gamma-ray opacity, photospheric temperature floor and host-galaxy extinction. We fix the optical opacity at 0.07\,cm$^2$\,g$^{-1}$ and the Milky Way extinction at $A_V=0.059$. Whereas \citeauthor{yang26} retained only solutions with an explosion within $\approx3$\,d of the gravitational-wave trigger, we give the explosion epoch a flat prior and infer it from the data. Adding shock-cooling emission from extended material~\cite{piro21} leaves the result unchanged, because the data do not constrain any early excess.

A one-zone model fixes the shape of the rise, so we also fit two empirical rise templates that bracket stripped-envelope light curves, applied to each band relative to its brightest observed point. The first is the \citeauthor{arnett82} light curve with the diffusion time set by the rise time, which is broad near peak. The second is a steeper rise with flux $\propto(t-t_{\rm exp})^2$, flat after peak. The free parameters are the explosion epoch, the rest-frame rise time, and a 0--0.3\,mag offset allowing the true peak to fall between observations. Neither template models the post-peak colour evolution, so we fit only detections before MJD~58758, with a 0.15\,mag template uncertainty added in quadrature. Non-detections enter through the probability that the model lies below each limit. We adopt either a flat rise-time prior on 5--40\,d, or a Gaussian centred on the mean Type Ib rise time of 21.3\,d quoted by~\citeauthor{yang26}, with an assumed scatter of 4\,d. The Arnett template is bright in the 1--2 weeks before peak, so the non-detections force it to explode late. The faint early phase of the $t^2$ template allows an earlier explosion.

Figure~\ref{fig:explosion_qwo} shows the results. The \textsc{redback} fit reproduces the full light curve (black curves), with $M_{\rm ej}\approx1.2\,M_\odot$, $v_{\rm ej}\approx9000$\,km\,s$^{-1}$ and $M_{\rm Ni}\approx0.28\,M_\odot$. It places the explosion at MJD~$58734.6^{+3.8}_{-4.9}$, consistent with the Arnett template, after S190901ap and most probably before S190910h.

\section{Evaluating the odds from public data}\label{sec:appendix_odds}
Equation~\ref{eq:O_pV} requires three quantities: the localisation term $\bar p_V$, the timing overlap $\I_t$, and the volumetric rate $\R_{\rm class}$. Each can be estimated from public data products without reanalysing the gravitational-wave data (with a caveat for low signal-to-noise ratio candidate gravitational-wave events), the process for which we outline below. These three quantities can then be substituted into Equation~\ref{eq:O_scaling}. For sub-threshold candidates, the result should be further multiplied by $p_{\rm astro}$.

\begin{figure}
    \centering
    \includegraphics[width=\columnwidth]{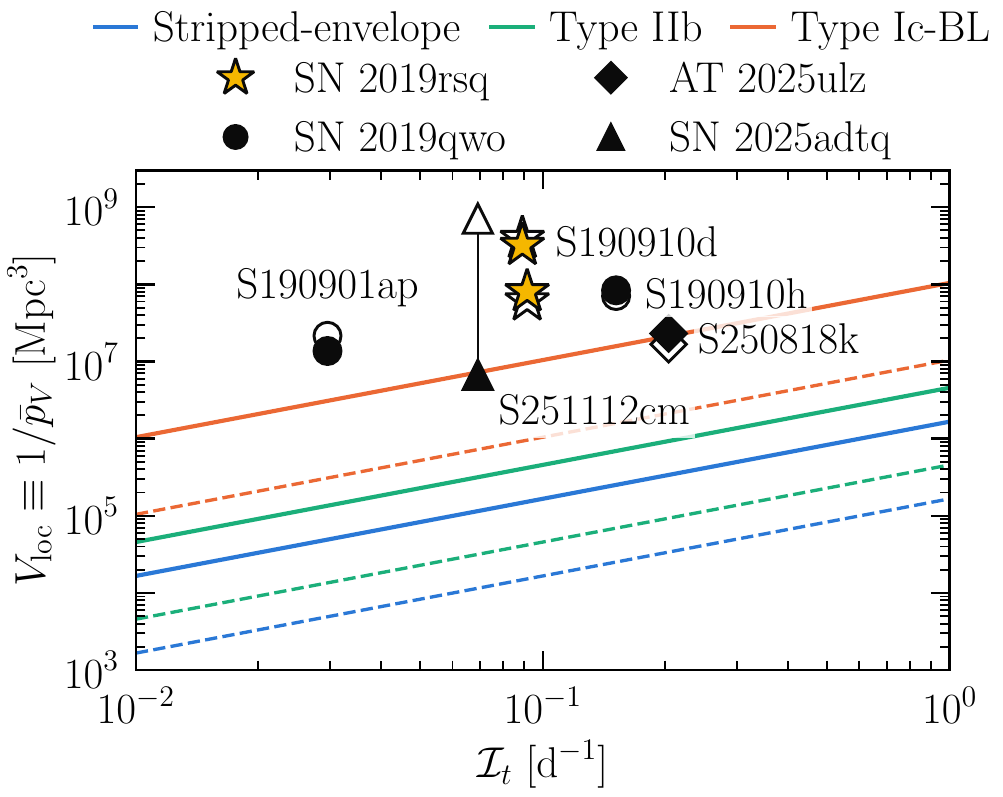}
    \caption{Odds of association for proposed gravitational-wave--supernova pairs, evaluated from public data products as described in this appendix. Axes and lines are as in Figure~\ref{fig:confident}. Marker shapes identify the supernova, and labels the gravitational-wave candidate; S190910h is paired with both SN~2019rsq and SN~2019qwo. Filled markers use the latest public sky map from full parameter estimation (\textsc{LALInference} for O3, \textsc{Bilby} for O4), and open markers the low-latency \textsc{Bayestar} map.}
    \label{fig:public_odds}
\end{figure}

\paragraph{Localisation.}
Sky maps for public alerts can be downloaded from each candidate's page on \textsc{GraceDB}~\cite{GraceDB} (\url{https://gracedb.ligo.org}), where rapid localisations (e.g., \texttt{bayestar.multiorder.fits}) may later be supplemented by maps from full parameter estimation (e.g., \textsc{LALInference} or \textsc{Bilby} files). Sky maps for catalogued events are distributed with the catalogue data releases, linked from the Gravitational Wave Open Science Center~\cite{GWOSC1,GWOSC2} (\url{https://gwosc.org}).

The sky maps are HEALPix maps~\cite{healpix} in which each pixel carries the posterior probability per steradian, $\hat\rho$ (\texttt{PROBDENSITY}), and the location, scale and normalisation of a parametrised distance distribution, $\hat\mu$, $\hat\sigma$ and $\hat N$ (\texttt{DISTMU}, \texttt{DISTSIGMA} and \texttt{DISTNORM})~\cite{singer16a,singer16b}. In the pixel containing the supernova, the posterior density per unit volume can be approximated as
\begin{align}
    p_V(\Omega_{\rm SN},d_L)\simeq(1+5z)\,\frac{\hat\rho\,\hat N}{\sqrt{2\pi}\,\hat\sigma}\exp\left[-\frac{(d_L-\hat\mu)^2}{2\hat\sigma^2}\right],\label{eq:pV_skymap}
\end{align}
where the factor $(1+5z)$, valid for $z\ll1$, converts from Euclidean volume to the time-dilated comoving volume in which supernova rates are quoted. Averaging over the supernova's distance uncertainty gives $\bar p_V$ (Equation~\ref{eq:I_and_pV}); for a supernova with a spectroscopic redshift, it is sufficient to evaluate Equation~\ref{eq:pV_skymap} at the supernova's luminosity distance. If only the 90\% credible volume $V_{90}$ is available, then $1/\bar p_V\geq0.24\,V_{90}$ for an approximately Gaussian posterior, with equality only if the supernova lies at the posterior peak.

\paragraph{Timing.}
Because both $p(t_{\rm exp}\,|\,d_{\rm EM})$ and $\pi(\Delta t\,|\,{\rm CA})$ are normalised, the timing overlap integral is bounded by
\begin{align}
    \I_t\leq\min\left[\max_{t_{\rm exp}}p(t_{\rm exp}\,|\,d_{\rm EM}),\ \max_{\Delta t}\pi(\Delta t\,|\,{\rm CA})\right].
\end{align}
An explosion epoch known only to within a window of width $W$ therefore gives $\I_t\lesssim1/W$, or $\approx0.1\,{\rm d}^{-1}$ for the $\sim10$-day windows implied by Type IIb rise times, while a precisely timed explosion gives $\I_t\to\pi(t_{\rm GW}-t_{\rm exp}\,|\,{\rm CA})$. The explosion epoch should be inferred by modelling the light curve, including pre-discovery non-detections (e.g., Appendix~\ref{sec:qwo_explosion}), rather than from a class-averaged rise time.

\paragraph{Rate.}
$\R_{\rm class}$ is the volumetric rate per unit comoving volume and source-frame time of the supernova class under consideration (e.g., Ref.~\cite{pessi25}). The class should be fixed \emph{before} the data are examined; if it is chosen because the candidate supernova belongs to it, the rate of the parent population (e.g., all stripped-envelope supernovae) should be used instead.

We apply the above procedure to the proposed associations, using only public data products. Figure~\ref{fig:public_odds} summarises the results, and the calculations can be reproduced with the notebook accompanying this paper.\footnote{\url{https://github.com/fipanther/SN2019rsq}} Throughout, we use the latest version of each public sky map (although note the preference for maps from full parameter estimation) and take $p_{\rm astro}=1-p_{\rm terr}$ from the latest public alert. We evaluate Equation~\ref{eq:pV_skymap} with the exact conversion to comoving volume, $(1+z)^3\,dd_L/dd_c$, rather than its low-redshift approximation $1+5z$, and adopt the Planck 2018 cosmology~\cite{planck18}. For supernovae with a host-galaxy redshift, we average over a Gaussian distance prior centred on the luminosity distance of the CMB-frame redshift, with a width corresponding to a peculiar velocity of $300\,{\rm km\,s^{-1}}$; other distance priors are given in each subsection. The delay prior is log-uniform between 1\,hr and 3\,d in the source frame, as in Section~\ref{sec:timing}. We take explosion epochs from light-curve fits where these are available (SN~2019qwo, AT~2025ulz and SN~2025adtq), and from the rise time for SN~2019rsq.
As a cruder alternative, we also quote $\I_t$ for an explosion distributed uniformly between the last non-detection at least as deep as the first detection and that detection. Finally, we use the volumetric rates of~\citeauthor{pessi25} for each supernova's own class and for all stripped-envelope supernovae. These are quoted for $h_{70}=1$; the Planck 2018 Hubble constant would lower them by 10\% and raise every $\mathcal{O}/\xi$ by 11\%.

\subsection{SN~2019rsq, S190910d, and S190910h}
We use the uniform 110--160\,Mpc distance prior of our \SNfixed{} parameter estimation and the rise-time-only timing of Section~\ref{sec:timing}, which gives $\I_t=0.089$ and $0.092\,{\rm d}^{-1}$ for S190910d and S190910h, respectively. The non-detection window begins 14\,d after both candidates, giving $\I_t=0$. The public \textsc{LALInference} maps~\cite{veitch15,S190910dGCN2,S190910hGCN2} give $1/\bar p_V=3.2\times10^8$ and $8.0\times10^7\,{\rm Mpc}^3$, and the \textsc{Bayestar} maps~\cite{bayestar} give $3.9\times10^8$ and $6.1\times10^7\,{\rm Mpc}^3$. With the Type IIb rate, the \textsc{LALInference} maps give $\mathcal{O}/\xi=0.013$ and 0.052, or 0.012 and 0.032 including $p_{\rm astro}$ (stars in Figure~\ref{fig:public_odds}). For S190910h, the public maps agree to within a factor of $\approx2$ with our parameter estimation. For S190910d, however, both are a factor of $\approx3\times10^5$ smaller than our $1\times10^{14}\,{\rm Mpc}^3$. Because the \textsc{LALInference} map is itself from full parameter estimation, this most likely reflects our broader prior, which allows mass ratios down to $q=0.02$ (Appendix~\ref{sec:pe_d}).

\subsection{SN~2019qwo, S190910h, and S190901ap}
We use the uniform 182--230\,Mpc distance prior of our \SNfixed{} parameter estimation and the explosion epoch from the \textsc{redback} fit of Appendix~\ref{sec:qwo_explosion}. Allowing up to 2\,d between the explosion and the onset of optical emission, and taking the most favourable value, gives $\I_t=0.15$ and $0.030\,{\rm d}^{-1}$ for S190910h and S190901ap, respectively. The non-detection window begins after both candidates, giving $\I_t=0$, but it ignores the fit, which places the explosion before the last deep non-detection. The public \textsc{LALInference} maps~\cite{veitch15,S190910hGCN2,S190901apGCN2} give $1/\bar p_V=8.4\times10^7$ and $1.4\times10^7\,{\rm Mpc}^3$, and the \textsc{Bayestar} maps~\cite{bayestar} give $7.1\times10^7$ and $2.2\times10^7\,{\rm Mpc}^3$. With the stripped-envelope rate, the \textsc{LALInference} maps give $\mathcal{O}/\xi=0.030$ and 0.036, or 0.018 and 0.031 including $p_{\rm astro}$ (circles in Figure~\ref{fig:public_odds}).

\subsection{AT~2025ulz and S250818k}\label{sec:appendix_ulz}

\citeauthor{kasliwal25} propose that AT~2025ulz (ZTF25abjmnps), a Type IIb supernova at redshift $z=0.0848$, is associated with S250818k, a low-significance, sub-solar-mass candidate with a low-latency false-alarm rate of $2.1\,{\rm yr}^{-1}$ and a 71\% probability of being terrestrial, i.e.\ $p_{\rm astro}=0.29$~\cite{S250818kGCN1}. The latest public sky map for S250818k is \texttt{Bilby.offline0.multiorder.fits}~\cite{S250818kGCN2}, with a 90\% credible area of $949\,{\rm deg}^2$.  This gives $1/\bar p_V=2.3\times10^7\,{\rm Mpc}^3$, compared with $1.7\times10^7\,{\rm Mpc}^3$ from the low-latency \textsc{Bayestar} map (\texttt{bayestar.multiorder.fits}, version 2)~\cite{S250818kGCN1}.

\citeauthor{kasliwal25} fit the light curve with \textsc{SNEC}~\cite{morozova15} and place the explosion 1.4\,d before S250818k, without quoting an uncertainty. Taking the explosion epoch to be Gaussian with a standard deviation of 0.5\,d, and the delay to be log-uniform between 1\,hr and 3\,d in the source frame, gives $\I_t=0.20\,{\rm d}^{-1}$. Taking the explosion instead to be uniformly distributed between the last ZTF non-detection ($r>21.0$, 0.84\,d before the trigger) and the first detection ($g=21.0$, 0.13\,d after)~\cite{kasliwal25} gives $\I_t=0.70\,{\rm d}^{-1}$. This, however, ignores the \textsc{SNEC} fit, which places the explosion before the non-detection, while the supernova was still fainter than the limit.

With the Type IIb rate, these give $\mathcal{O}/\xi=0.40$ (0.15 for the stripped-envelope rate), or 0.12 including $p_{\rm astro}$. The non-detection window raises this to $\mathcal{O}/\xi=1.4$, or 2.0 if the delay is instead log-uniform between 1\,minute and 1\,day, matching the ``minutes to hours'' of \citeauthor{kasliwal25}. Including $p_{\rm astro}$, these become 0.41 and 0.58. None of these approaches the $\mathcal{O}\geq10$ required for a confident association, for any $\xi\leq1$. We show the \textsc{SNEC}-based values as the diamonds in Figure~\ref{fig:public_odds}, filled for the \textsc{Bilby} map and open for the \textsc{Bayestar} map.

\subsection{SN~2025adtq and S251112cm}\label{sec:appendix_adtq}
\citeauthor{hall26} propose that SN~2025adtq (ZTF25aceeneu), a Type IIb supernova at host-galaxy redshift $z=0.0333$~\cite{hall26,ZTFBTS1}, is associated with S251112cm, a sub-solar-mass candidate found by the MBTA~\cite{MBTA} sub-solar-mass search with a false-alarm rate of about one per 6\,yr~\cite{S251112cmGCN1}, later revised to one per 4\,yr~\cite{S251112cmGCN2}. No $p_{\rm astro}$ was published for this candidate~\cite{S251112cmGCN1}, so we quote $\mathcal{O}/\xi$ alone. The latest public sky map is \texttt{Bilby.multiorder.fits} (version 1)~\cite{S251112cmGCN2}, with a 90\% credible area of $1681\,{\rm deg}^2$. At the supernova's CMB-frame redshift of 0.0342 (156\,Mpc), this gives $1/\bar p_V=6.7\times10^6\,{\rm Mpc}^3$. The low-latency \textsc{Bayestar} map (\texttt{bayestar.multiorder.fits}, version 1)~\cite{S251112cmGCN1} places the supernova at the edge of its 99.9\% credible region, giving $1/\bar p_V=7.1\times10^8\,{\rm Mpc}^3$, a factor of $\approx100$ larger.

\citeauthor{hall26} fit hydrodynamical light-curve models (\textsc{SuperSNEC}) to the multi-band photometry and find an explosion epoch of MJD $60988.7\pm1$, 2.9\,d before S251112cm. This lies near the upper end of the delay prior, giving $\I_t=0.069\,{\rm d}^{-1}$. The non-detection window is undefined: ZTF first detected the supernova 0.9\,d after the trigger ($r=20.46$)~\cite{alerce}, but no ZTF non-detection in the preceding 20\,d is that deep.

With the Type IIb rate, these give $\mathcal{O}/\xi=0.47$ (0.17 for the stripped-envelope rate), or 0.0045 with the \textsc{Bayestar} map. We show these values as the triangles in Figure~\ref{fig:public_odds}, filled for the \textsc{Bilby} map and open for the \textsc{Bayestar} map.

\bibliography{refs}
\end{document}

%% file: numbers.tex
\newcommand{\lnIdOmega}{-6.5}  
\newcommand{\IdOmegaInv}{700}  
\newcommand{\dLmaxD}{10}  
\newcommand{\dLmaxDAlt}{5}  
\newcommand{\lnIdOmegaAlt}{-7.56}  
\newcommand{\lnIhOmega}{2.7}  
\newcommand{\lnIhOmegaErr}{0.2}  
\newcommand{\IhOmega}{15}  
\newcommand{\lnIhOmegaBBH}{2.4}  
\newcommand{\lnIhOmegaQwo}{2.2}  
\newcommand{\lnIapOmegaQwo}{3.0}  
\newcommand{\lnIapOmegaQwoErr}{0.2}  
\newcommand{\ItdRsq}{0.089}  
\newcommand{\OxidRsq}{3.5\times10^{-8}}  
\newcommand{\IthRsq}{0.092}  
\newcommand{\OxihRsq}{0.1}  
\newcommand{\PbothRsq}{3.5\times10^{-9}}  
\newcommand{\lnBSNd}{7.2}  
\newcommand{\snrap}{6.9}  
\newcommand{\snrapL}{6.7}  
\newcommand{\snrapV}{1.8}  
\newcommand{\qMaxLd}{0.026}  
\newcommand{\chiMaxLd}{0.12}  
\newcommand{\qMaxLdIASlike}{0.24}  
\newcommand{\chiMaxLdIASlike}{-0.18}  
\newcommand{\qMaxLIASiso}{0.083}  
\newcommand{\chiMaxLIASiso}{-0.60}  
\newcommand{\qMaxLIASunif}{0.086}  
\newcommand{\chiMaxLIASunif}{-0.69}  
\newcommand{\lnBdH}{0.6}  
\newcommand{\lnBdL}{1.4}  
\newcommand{\lnBdV}{-0.03}  
\newcommand{\lnBCRdOne}{5.3}  
\newcommand{\lnBCRdHalf}{6.0}  
\newcommand{\lnBCRdTenth}{6.9}  

%% file: GWEMcoincidences.bbl
\begin{thebibliography}{59}%
\makeatletter
\providecommand \@ifxundefined [1]{%
 \@ifx{#1\undefined}
}%
\providecommand \@ifnum [1]{%
 \ifnum #1\expandafter \@firstoftwo
 \else \expandafter \@secondoftwo
 \fi
}%
\providecommand \@ifx [1]{%
 \ifx #1\expandafter \@firstoftwo
 \else \expandafter \@secondoftwo
 \fi
}%
\providecommand \natexlab [1]{#1}%
\providecommand \enquote  [1]{``#1''}%
\providecommand \bibnamefont  [1]{#1}%
\providecommand \bibfnamefont [1]{#1}%
\providecommand \citenamefont [1]{#1}%
\providecommand \href@noop [0]{\@secondoftwo}%
\providecommand \href [0]{\begingroup \@sanitize@url \@href}%
\providecommand \@href[1]{\@@startlink{#1}\@@href}%
\providecommand \@@href[1]{\endgroup#1\@@endlink}%
\providecommand \@sanitize@url [0]{\catcode `\\12\catcode `\$12\catcode `\&12\catcode `\#12\catcode `\^12\catcode `\_12\catcode `\%12\relax}%
\providecommand \@@startlink[1]{}%
\providecommand \@@endlink[0]{}%
\providecommand \url  [0]{\begingroup\@sanitize@url \@url }%
\providecommand \@url [1]{\endgroup\@href {#1}{\urlprefix }}%
\providecommand \urlprefix  [0]{URL }%
\providecommand \Eprint [0]{\href }%
\providecommand \doibase [0]{https://doi.org/}%
\providecommand \selectlanguage [0]{\@gobble}%
\providecommand \bibinfo  [0]{\@secondoftwo}%
\providecommand \bibfield  [0]{\@secondoftwo}%
\providecommand \translation [1]{[#1]}%
\providecommand \BibitemOpen [0]{}%
\providecommand \bibitemStop [0]{}%
\providecommand \bibitemNoStop [0]{.\EOS\space}%
\providecommand \EOS [0]{\spacefactor3000\relax}%
\providecommand \BibitemShut  [1]{\csname bibitem#1\endcsname}%
\let\auto@bib@innerbib\@empty
\bibitem [{\citenamefont {Yang}\ \emph {et~al.}(2026)\citenamefont {Yang} \emph {et~al.}}]{yang26}%
  \BibitemOpen
  \bibfield  {author} {\bibinfo {author} {\bibfnamefont {S.}~\bibnamefont {Yang}} \emph {et~al.},\ }\href@noop {} {\bibinfo {title} {{A temporally clustered gravitational wave pair and a Type IIb supernova}}} (\bibinfo {year} {2026}),\ \Eprint {https://arxiv.org/abs/2611.00440} {arXiv:2611.00440 [astro-ph.HE]} \BibitemShut {NoStop}%
\bibitem [{\citenamefont {{Abbott}}\ \emph {et~al.}(2017{\natexlab{a}})\citenamefont {{Abbott}}, \citenamefont {{Abbott}}, \citenamefont {{Abbott}} \emph {et~al.}}]{GW170817a}%
  \BibitemOpen
  \bibfield  {author} {\bibinfo {author} {\bibfnamefont {B.~P.}\ \bibnamefont {{Abbott}}}, \bibinfo {author} {\bibfnamefont {R.}~\bibnamefont {{Abbott}}}, \bibinfo {author} {\bibfnamefont {T.~D.}\ \bibnamefont {{Abbott}}}, \emph {et~al.},\ }\bibfield  {title} {\bibinfo {title} {{GW170817: Observation of Gravitational Waves from a Binary Neutron Star Inspiral}},\ }\href {https://doi.org/10.1103/PhysRevLett.119.161101} {\bibfield  {journal} {\bibinfo  {journal} {Phys. Rev. Lett.}\ }\textbf {\bibinfo {volume} {119}},\ \bibinfo {eid} {161101} (\bibinfo {year} {2017}{\natexlab{a}})},\ \Eprint {https://arxiv.org/abs/1710.05832} {arXiv:1710.05832 [gr-qc]} \BibitemShut {NoStop}%
\bibitem [{\citenamefont {{Abbott}}\ \emph {et~al.}(2017{\natexlab{b}})\citenamefont {{Abbott}}, \citenamefont {{Abbott}}, \citenamefont {{Abbott}} \emph {et~al.}}]{GW170817b}%
  \BibitemOpen
  \bibfield  {author} {\bibinfo {author} {\bibfnamefont {B.~P.}\ \bibnamefont {{Abbott}}}, \bibinfo {author} {\bibfnamefont {R.}~\bibnamefont {{Abbott}}}, \bibinfo {author} {\bibfnamefont {T.~D.}\ \bibnamefont {{Abbott}}}, \emph {et~al.},\ }\bibfield  {title} {\bibinfo {title} {{Multi-messenger Observations of a Binary Neutron Star Merger}},\ }\href {https://doi.org/10.3847/2041-8213/aa91c9} {\bibfield  {journal} {\bibinfo  {journal} {Astrophys. J. Lett.}\ }\textbf {\bibinfo {volume} {848}},\ \bibinfo {eid} {L12} (\bibinfo {year} {2017}{\natexlab{b}})},\ \Eprint {https://arxiv.org/abs/1710.05833} {arXiv:1710.05833 [astro-ph.HE]} \BibitemShut {NoStop}%
\bibitem [{\citenamefont {{Piro}}\ and\ \citenamefont {{Pfahl}}(2007)}]{piro07}%
  \BibitemOpen
  \bibfield  {author} {\bibinfo {author} {\bibfnamefont {A.~L.}\ \bibnamefont {{Piro}}}\ and\ \bibinfo {author} {\bibfnamefont {E.}~\bibnamefont {{Pfahl}}},\ }\bibfield  {title} {\bibinfo {title} {{Fragmentation of Collapsar Disks and the Production of Gravitational Waves}},\ }\href {https://doi.org/10.1086/511672} {\bibfield  {journal} {\bibinfo  {journal} {Astrophys. J.}\ }\textbf {\bibinfo {volume} {658}},\ \bibinfo {pages} {1173} (\bibinfo {year} {2007})},\ \Eprint {https://arxiv.org/abs/astro-ph/0610696} {arXiv:astro-ph/0610696 [astro-ph]} \BibitemShut {NoStop}%
\bibitem [{\citenamefont {{Metzger}}\ \emph {et~al.}(2024)\citenamefont {{Metzger}}, \citenamefont {{Hui}},\ and\ \citenamefont {{Cantiello}}}]{metzger24}%
  \BibitemOpen
  \bibfield  {author} {\bibinfo {author} {\bibfnamefont {B.~D.}\ \bibnamefont {{Metzger}}}, \bibinfo {author} {\bibfnamefont {L.}~\bibnamefont {{Hui}}},\ and\ \bibinfo {author} {\bibfnamefont {M.}~\bibnamefont {{Cantiello}}},\ }\bibfield  {title} {\bibinfo {title} {{Fragmentation in Gravitationally Unstable Collapsar Disks and Subsolar Neutron Star Mergers}},\ }\href {https://doi.org/10.3847/2041-8213/ad6990} {\bibfield  {journal} {\bibinfo  {journal} {Astrophys. J. Lett.}\ }\textbf {\bibinfo {volume} {971}},\ \bibinfo {eid} {L34} (\bibinfo {year} {2024})},\ \Eprint {https://arxiv.org/abs/2407.07955} {arXiv:2407.07955 [astro-ph.HE]} \BibitemShut {NoStop}%
\bibitem [{\citenamefont {{Chen}}\ and\ \citenamefont {{Metzger}}(2025)}]{chen25}%
  \BibitemOpen
  \bibfield  {author} {\bibinfo {author} {\bibfnamefont {Y.-X.}\ \bibnamefont {{Chen}}}\ and\ \bibinfo {author} {\bibfnamefont {B.~D.}\ \bibnamefont {{Metzger}}},\ }\bibfield  {title} {\bibinfo {title} {{Gravitational Instability and Fragmentation in Collapsar Disks Supports the Formation of Subsolar Neutron Stars}},\ }\href {https://doi.org/10.3847/2041-8213/ae045d} {\bibfield  {journal} {\bibinfo  {journal} {Astrophys. J. Lett.}\ }\textbf {\bibinfo {volume} {991}},\ \bibinfo {eid} {L22} (\bibinfo {year} {2025})},\ \Eprint {https://arxiv.org/abs/2508.17183} {arXiv:2508.17183 [astro-ph.HE]} \BibitemShut {NoStop}%
\bibitem [{\citenamefont {{Lerner}}\ \emph {et~al.}(2026)\citenamefont {{Lerner}}, \citenamefont {{Stone}},\ and\ \citenamefont {{Ofengeim}}}]{lerner26}%
  \BibitemOpen
  \bibfield  {author} {\bibinfo {author} {\bibfnamefont {Y.}~\bibnamefont {{Lerner}}}, \bibinfo {author} {\bibfnamefont {N.~C.}\ \bibnamefont {{Stone}}},\ and\ \bibinfo {author} {\bibfnamefont {D.~D.}\ \bibnamefont {{Ofengeim}}},\ }\bibfield  {title} {\bibinfo {title} {{Fragmentation in collapsar discs: migration, growth, and emission}},\ }\href {https://doi.org/10.1093/mnras/staf1835} {\bibfield  {journal} {\bibinfo  {journal} {Mon. Not. R. Astron. Soc.}\ }\textbf {\bibinfo {volume} {545}},\ \bibinfo {eid} {staf1835} (\bibinfo {year} {2026})},\ \Eprint {https://arxiv.org/abs/2505.21617} {arXiv:2505.21617 [astro-ph.HE]} \BibitemShut {NoStop}%
\bibitem [{\citenamefont {{Baibhav}}\ \emph {et~al.}(2026)\citenamefont {{Baibhav}}, \citenamefont {{Metzger}},\ and\ \citenamefont {{Hui}}}]{baibhav26}%
  \BibitemOpen
  \bibfield  {author} {\bibinfo {author} {\bibfnamefont {V.}~\bibnamefont {{Baibhav}}}, \bibinfo {author} {\bibfnamefont {B.~D.}\ \bibnamefont {{Metzger}}},\ and\ \bibinfo {author} {\bibfnamefont {L.}~\bibnamefont {{Hui}}},\ }\bibfield  {title} {\bibinfo {title} {{A Collapsar-Disk Origin for GW190814}},\ }\href {https://doi.org/10.48550/arXiv.2606.23786} {\bibfield  {journal} {\bibinfo  {journal} {arXiv e-prints}\ ,\ \bibinfo {eid} {arXiv:2606.23786}} (\bibinfo {year} {2026})},\ \Eprint {https://arxiv.org/abs/2606.23786} {arXiv:2606.23786 [astro-ph.HE]} \BibitemShut {NoStop}%
\bibitem [{\citenamefont {{Kasliwal}}\ \emph {et~al.}(2025)\citenamefont {{Kasliwal}}, \citenamefont {{Ahumada}}, \citenamefont {{Stein}} \emph {et~al.}}]{kasliwal25}%
  \BibitemOpen
  \bibfield  {author} {\bibinfo {author} {\bibfnamefont {M.~M.}\ \bibnamefont {{Kasliwal}}}, \bibinfo {author} {\bibfnamefont {T.}~\bibnamefont {{Ahumada}}}, \bibinfo {author} {\bibfnamefont {R.}~\bibnamefont {{Stein}}}, \emph {et~al.},\ }\bibfield  {title} {\bibinfo {title} {{ZTF25abjmnps (AT2025ulz) and S250818k: A Candidate Superkilonova from a Subthreshold Subsolar Gravitational-wave Trigger}},\ }\href {https://doi.org/10.3847/2041-8213/ae2000} {\bibfield  {journal} {\bibinfo  {journal} {Astrophys. J. Lett.}\ }\textbf {\bibinfo {volume} {995}},\ \bibinfo {eid} {L59} (\bibinfo {year} {2025})},\ \Eprint {https://arxiv.org/abs/2510.23732} {arXiv:2510.23732 [astro-ph.HE]} \BibitemShut {NoStop}%
\bibitem [{\citenamefont {{Hall}}\ \emph {et~al.}(2026)\citenamefont {{Hall}}, \citenamefont {{Ahumada}}, \citenamefont {{Gassert}} \emph {et~al.}}]{hall26}%
  \BibitemOpen
  \bibfield  {author} {\bibinfo {author} {\bibfnamefont {X.~J.}\ \bibnamefont {{Hall}}}, \bibinfo {author} {\bibfnamefont {T.}~\bibnamefont {{Ahumada}}}, \bibinfo {author} {\bibfnamefont {J.}~\bibnamefont {{Gassert}}}, \emph {et~al.},\ }\bibfield  {title} {\bibinfo {title} {{Electromagnetic Follow-up of the Sub-Solar Mass Gravitational Wave Candidate S251112cm: Kilonova Constraints and a Coincident IIb Supernova}},\ }\href {https://doi.org/10.48550/arXiv.2605.10940} {\bibfield  {journal} {\bibinfo  {journal} {arXiv e-prints}\ ,\ \bibinfo {eid} {arXiv:2605.10940}} (\bibinfo {year} {2026})},\ \Eprint {https://arxiv.org/abs/2605.10940} {arXiv:2605.10940 [astro-ph.HE]} \BibitemShut {NoStop}%
\bibitem [{\citenamefont {{Fremling}}\ \emph {et~al.}(2020)\citenamefont {{Fremling}}, \citenamefont {{Miller}}, \citenamefont {{Sharma}} \emph {et~al.}}]{ZTFBTS1}%
  \BibitemOpen
  \bibfield  {author} {\bibinfo {author} {\bibfnamefont {C.}~\bibnamefont {{Fremling}}}, \bibinfo {author} {\bibfnamefont {A.~A.}\ \bibnamefont {{Miller}}}, \bibinfo {author} {\bibfnamefont {Y.}~\bibnamefont {{Sharma}}}, \emph {et~al.},\ }\bibfield  {title} {\bibinfo {title} {{The Zwicky Transient Facility Bright Transient Survey. I. Spectroscopic Classification and the Redshift Completeness of Local Galaxy Catalogs}},\ }\href {https://doi.org/10.3847/1538-4357/ab8943} {\bibfield  {journal} {\bibinfo  {journal} {Astrophys. J.}\ }\textbf {\bibinfo {volume} {895}},\ \bibinfo {eid} {32} (\bibinfo {year} {2020})},\ \Eprint {https://arxiv.org/abs/1910.12973} {arXiv:1910.12973 [astro-ph.HE]} \BibitemShut {NoStop}%
\bibitem [{\citenamefont {{Perley}}\ \emph {et~al.}(2020)\citenamefont {{Perley}}, \citenamefont {{Fremling}}, \citenamefont {{Sollerman}} \emph {et~al.}}]{ZTFBTS2}%
  \BibitemOpen
  \bibfield  {author} {\bibinfo {author} {\bibfnamefont {D.~A.}\ \bibnamefont {{Perley}}}, \bibinfo {author} {\bibfnamefont {C.}~\bibnamefont {{Fremling}}}, \bibinfo {author} {\bibfnamefont {J.}~\bibnamefont {{Sollerman}}}, \emph {et~al.},\ }\bibfield  {title} {\bibinfo {title} {{The Zwicky Transient Facility Bright Transient Survey. II. A Public Statistical Sample for Exploring Supernova Demographics}},\ }\href {https://doi.org/10.3847/1538-4357/abbd98} {\bibfield  {journal} {\bibinfo  {journal} {Astrophys. J.}\ }\textbf {\bibinfo {volume} {904}},\ \bibinfo {eid} {35} (\bibinfo {year} {2020})},\ \Eprint {https://arxiv.org/abs/2009.01242} {arXiv:2009.01242 [astro-ph.HE]} \BibitemShut {NoStop}%
\bibitem [{\citenamefont {{Rehemtulla}}\ \emph {et~al.}(2024)\citenamefont {{Rehemtulla}}, \citenamefont {{Miller}}, \citenamefont {{Jegou Du Laz}} \emph {et~al.}}]{ZTFBTS3}%
  \BibitemOpen
  \bibfield  {author} {\bibinfo {author} {\bibfnamefont {N.}~\bibnamefont {{Rehemtulla}}}, \bibinfo {author} {\bibfnamefont {A.~A.}\ \bibnamefont {{Miller}}}, \bibinfo {author} {\bibfnamefont {T.}~\bibnamefont {{Jegou Du Laz}}}, \emph {et~al.},\ }\bibfield  {title} {\bibinfo {title} {{The Zwicky Transient Facility Bright Transient Survey. III. BTSbot: Automated Identification and Follow-up of Bright Transients with Deep Learning}},\ }\href {https://doi.org/10.3847/1538-4357/ad5666} {\bibfield  {journal} {\bibinfo  {journal} {Astrophys. J.}\ }\textbf {\bibinfo {volume} {972}},\ \bibinfo {eid} {7} (\bibinfo {year} {2024})},\ \Eprint {https://arxiv.org/abs/2401.15167} {arXiv:2401.15167 [astro-ph.IM]} \BibitemShut {NoStop}%
\bibitem [{\citenamefont {{Ashton}}\ \emph {et~al.}(2018)\citenamefont {{Ashton}}, \citenamefont {{Burns}}, \citenamefont {{Dal Canton}}, \citenamefont {{Dent}}, \citenamefont {{Eggenstein}}, \citenamefont {{Nielsen}}, \citenamefont {{Prix}}, \citenamefont {{Was}},\ and\ \citenamefont {{Zhu}}}]{ashton18}%
  \BibitemOpen
  \bibfield  {author} {\bibinfo {author} {\bibfnamefont {G.}~\bibnamefont {{Ashton}}}, \bibinfo {author} {\bibfnamefont {E.}~\bibnamefont {{Burns}}}, \bibinfo {author} {\bibfnamefont {T.}~\bibnamefont {{Dal Canton}}}, \bibinfo {author} {\bibfnamefont {T.}~\bibnamefont {{Dent}}}, \bibinfo {author} {\bibfnamefont {H.-B.}\ \bibnamefont {{Eggenstein}}}, \bibinfo {author} {\bibfnamefont {A.~B.}\ \bibnamefont {{Nielsen}}}, \bibinfo {author} {\bibfnamefont {R.}~\bibnamefont {{Prix}}}, \bibinfo {author} {\bibfnamefont {M.}~\bibnamefont {{Was}}},\ and\ \bibinfo {author} {\bibfnamefont {S.~J.}\ \bibnamefont {{Zhu}}},\ }\bibfield  {title} {\bibinfo {title} {{Coincident Detection Significance in Multimessenger Astronomy}},\ }\href {https://doi.org/10.3847/1538-4357/aabfd2} {\bibfield  {journal} {\bibinfo  {journal} {Astrophys. J.}\ }\textbf {\bibinfo {volume} {860}},\ \bibinfo {eid} {6} (\bibinfo {year} {2018})},\ \Eprint {https://arxiv.org/abs/1712.05392} {arXiv:1712.05392 [astro-ph.HE]} \BibitemShut {NoStop}%
\bibitem [{\citenamefont {{Aasi}}\ \emph {et~al.}(2015)\citenamefont {{Aasi}}, \citenamefont {{Abbott}}, \citenamefont {{Abbott}}, \citenamefont {{Abbott}}, \citenamefont {{Abernathy}} \emph {et~al.}}]{aasi15}%
  \BibitemOpen
  \bibfield  {author} {\bibinfo {author} {\bibfnamefont {J.}~\bibnamefont {{Aasi}}}, \bibinfo {author} {\bibfnamefont {B.~P.}\ \bibnamefont {{Abbott}}}, \bibinfo {author} {\bibfnamefont {R.}~\bibnamefont {{Abbott}}}, \bibinfo {author} {\bibfnamefont {T.}~\bibnamefont {{Abbott}}}, \bibinfo {author} {\bibfnamefont {M.~R.}\ \bibnamefont {{Abernathy}}}, \emph {et~al.},\ }\bibfield  {title} {\bibinfo {title} {{Advanced LIGO}},\ }\href {https://doi.org/10.1088/0264-9381/32/7/074001} {\bibfield  {journal} {\bibinfo  {journal} {Classical and Quantum Gravity}\ }\textbf {\bibinfo {volume} {32}},\ \bibinfo {eid} {074001} (\bibinfo {year} {2015})},\ \Eprint {https://arxiv.org/abs/1411.4547} {arXiv:1411.4547 [gr-qc]} \BibitemShut {NoStop}%
\bibitem [{\citenamefont {{Acernese}}\ \emph {et~al.}(2015)\citenamefont {{Acernese}} \emph {et~al.}}]{acernese15}%
  \BibitemOpen
  \bibfield  {author} {\bibinfo {author} {\bibfnamefont {F.}~\bibnamefont {{Acernese}}} \emph {et~al.},\ }\bibfield  {title} {\bibinfo {title} {{Advanced Virgo: a second-generation interferometric gravitational wave detector}},\ }\href {https://doi.org/10.1088/0264-9381/32/2/024001} {\bibfield  {journal} {\bibinfo  {journal} {Classical and Quantum Gravity}\ }\textbf {\bibinfo {volume} {32}},\ \bibinfo {eid} {024001} (\bibinfo {year} {2015})},\ \Eprint {https://arxiv.org/abs/1408.3978} {arXiv:1408.3978 [gr-qc]} \BibitemShut {NoStop}%
\bibitem [{\citenamefont {Akutsu}\ \emph {et~al.}(2021)\citenamefont {Akutsu} \emph {et~al.}}]{akutsu21}%
  \BibitemOpen
  \bibfield  {author} {\bibinfo {author} {\bibfnamefont {T.}~\bibnamefont {Akutsu}} \emph {et~al.},\ }\bibfield  {title} {\bibinfo {title} {Overview of kagra: Detector design and construction history},\ }\href {https://doi.org/10.1093/ptep/ptaa125} {\bibfield  {journal} {\bibinfo  {journal} {Progress of Theoretical and Experimental Physics}\ }\textbf {\bibinfo {volume} {2021}},\ \bibinfo {pages} {05A101} (\bibinfo {year} {2021})},\ \Eprint {https://arxiv.org/abs/https://academic.oup.com/ptep/article-pdf/2021/5/05A101/37974994/ptaa125.pdf} {https://academic.oup.com/ptep/article-pdf/2021/5/05A101/37974994/ptaa125.pdf} \BibitemShut {NoStop}%
\bibitem [{\citenamefont {{Abac}}\ \emph {et~al.}(2026)\citenamefont {{Abac}}, \citenamefont {{Abe}}, \citenamefont {{Abouelfettouh}} \emph {et~al.}}]{GWTC5}%
  \BibitemOpen
  \bibfield  {author} {\bibinfo {author} {\bibfnamefont {A.~G.}\ \bibnamefont {{Abac}}}, \bibinfo {author} {\bibfnamefont {A.}~\bibnamefont {{Abe}}}, \bibinfo {author} {\bibfnamefont {I.}~\bibnamefont {{Abouelfettouh}}}, \emph {et~al.},\ }\bibfield  {title} {\bibinfo {title} {{GWTC-5.0: Observations from the Second Part of the Fourth LIGO-Virgo-KAGRA Observing Run and Updates to the Gravitational-Wave Transient Catalog}},\ }\href {https://doi.org/10.48550/arXiv.2605.27225} {\bibfield  {journal} {\bibinfo  {journal} {arXiv e-prints}\ ,\ \bibinfo {eid} {arXiv:2605.27225}} (\bibinfo {year} {2026})},\ \Eprint {https://arxiv.org/abs/2605.27225} {arXiv:2605.27225 [gr-qc]} \BibitemShut {NoStop}%
\bibitem [{\citenamefont {{Ashton}}\ \emph {et~al.}(2019)\citenamefont {{Ashton}}, \citenamefont {{H{\"u}bner}}, \citenamefont {{Lasky}}, \citenamefont {{Talbot}} \emph {et~al.}}]{ashton19}%
  \BibitemOpen
  \bibfield  {author} {\bibinfo {author} {\bibfnamefont {G.}~\bibnamefont {{Ashton}}}, \bibinfo {author} {\bibfnamefont {M.}~\bibnamefont {{H{\"u}bner}}}, \bibinfo {author} {\bibfnamefont {P.~D.}\ \bibnamefont {{Lasky}}}, \bibinfo {author} {\bibfnamefont {C.}~\bibnamefont {{Talbot}}}, \emph {et~al.},\ }\bibfield  {title} {\bibinfo {title} {{BILBY: A User-friendly Bayesian Inference Library for Gravitational-wave Astronomy}},\ }\href {https://doi.org/10.3847/1538-4365/ab06fc} {\bibfield  {journal} {\bibinfo  {journal} {Astrophys. J. Supp.}\ }\textbf {\bibinfo {volume} {241}},\ \bibinfo {eid} {27} (\bibinfo {year} {2019})},\ \Eprint {https://arxiv.org/abs/1811.02042} {arXiv:1811.02042 [astro-ph.IM]} \BibitemShut {NoStop}%
\bibitem [{\citenamefont {{Romero-Shaw}}\ \emph {et~al.}(2020)\citenamefont {{Romero-Shaw}}, \citenamefont {{Talbot}}, \citenamefont {{Biscoveanu}} \emph {et~al.}}]{romeroshaw20}%
  \BibitemOpen
  \bibfield  {author} {\bibinfo {author} {\bibfnamefont {I.~M.}\ \bibnamefont {{Romero-Shaw}}}, \bibinfo {author} {\bibfnamefont {C.}~\bibnamefont {{Talbot}}}, \bibinfo {author} {\bibfnamefont {S.}~\bibnamefont {{Biscoveanu}}}, \emph {et~al.},\ }\bibfield  {title} {\bibinfo {title} {{Bayesian inference for compact binary coalescences with BILBY: validation and application to the first LIGO-Virgo gravitational-wave transient catalogue}},\ }\href {https://doi.org/10.1093/mnras/staa2850} {\bibfield  {journal} {\bibinfo  {journal} {Mon. Not. R. Astron. Soc.}\ }\textbf {\bibinfo {volume} {499}},\ \bibinfo {pages} {3295} (\bibinfo {year} {2020})},\ \Eprint {https://arxiv.org/abs/2006.00714} {arXiv:2006.00714 [astro-ph.IM]} \BibitemShut {NoStop}%
\bibitem [{\citenamefont {Speagle}(2020)}]{speagle20}%
  \BibitemOpen
  \bibfield  {author} {\bibinfo {author} {\bibfnamefont {J.~S.}\ \bibnamefont {Speagle}},\ }\bibfield  {title} {\bibinfo {title} {{dynesty: a dynamic nested sampling package for estimating Bayesian posteriors and evidences}},\ }\href {https://doi.org/10.1093/mnras/staa278} {\bibfield  {journal} {\bibinfo  {journal} {Mon. Not. R. Astron. Soc.}\ }\textbf {\bibinfo {volume} {493}},\ \bibinfo {pages} {3132} (\bibinfo {year} {2020})},\ \Eprint {https://arxiv.org/abs/1904.02180} {arXiv:1904.02180 [astro-ph.IM]} \BibitemShut {NoStop}%
\bibitem [{\citenamefont {{Abbott}}\ \emph {et~al.}(2021{\natexlab{a}})\citenamefont {{Abbott}}, \citenamefont {{Abbott}}, \citenamefont {{Abraham}} \emph {et~al.}}]{GWTC2}%
  \BibitemOpen
  \bibfield  {author} {\bibinfo {author} {\bibfnamefont {R.}~\bibnamefont {{Abbott}}}, \bibinfo {author} {\bibfnamefont {T.~D.}\ \bibnamefont {{Abbott}}}, \bibinfo {author} {\bibfnamefont {S.}~\bibnamefont {{Abraham}}}, \emph {et~al.},\ }\bibfield  {title} {\bibinfo {title} {{GWTC-2: Compact Binary Coalescences Observed by LIGO and Virgo during the First Half of the Third Observing Run}},\ }\href {https://doi.org/10.1103/PhysRevX.11.021053} {\bibfield  {journal} {\bibinfo  {journal} {Physical Review X}\ }\textbf {\bibinfo {volume} {11}},\ \bibinfo {eid} {021053} (\bibinfo {year} {2021}{\natexlab{a}})},\ \Eprint {https://arxiv.org/abs/2010.14527} {arXiv:2010.14527 [gr-qc]} \BibitemShut {NoStop}%
\bibitem [{\citenamefont {Olsen}\ \emph {et~al.}(2022)\citenamefont {Olsen}, \citenamefont {Venumadhav}, \citenamefont {Mushkin}, \citenamefont {Roulet}, \citenamefont {Zackay},\ and\ \citenamefont {Zaldarriaga}}]{olsen22}%
  \BibitemOpen
  \bibfield  {author} {\bibinfo {author} {\bibfnamefont {S.}~\bibnamefont {Olsen}}, \bibinfo {author} {\bibfnamefont {T.}~\bibnamefont {Venumadhav}}, \bibinfo {author} {\bibfnamefont {J.}~\bibnamefont {Mushkin}}, \bibinfo {author} {\bibfnamefont {J.}~\bibnamefont {Roulet}}, \bibinfo {author} {\bibfnamefont {B.}~\bibnamefont {Zackay}},\ and\ \bibinfo {author} {\bibfnamefont {M.}~\bibnamefont {Zaldarriaga}},\ }\bibfield  {title} {\bibinfo {title} {{New binary black hole mergers in the LIGO-Virgo O3a data}},\ }\href {https://doi.org/10.1103/PhysRevD.106.043009} {\bibfield  {journal} {\bibinfo  {journal} {Phys. Rev. D}\ }\textbf {\bibinfo {volume} {106}},\ \bibinfo {pages} {043009} (\bibinfo {year} {2022})},\ \Eprint {https://arxiv.org/abs/2201.02252} {arXiv:2201.02252 [astro-ph.HE]} \BibitemShut {NoStop}%
\bibitem [{\citenamefont {Olsen}\ \emph {et~al.}(2024)\citenamefont {Olsen}, \citenamefont {Nerella}, \citenamefont {Mushkin}, \citenamefont {Roulet}, \citenamefont {Zackay}, \citenamefont {Zaldarriaga},\ and\ \citenamefont {Mehta}}]{IASPosteriors}%
  \BibitemOpen
  \bibfield  {author} {\bibinfo {author} {\bibfnamefont {S.}~\bibnamefont {Olsen}}, \bibinfo {author} {\bibfnamefont {T.~V.}\ \bibnamefont {Nerella}}, \bibinfo {author} {\bibfnamefont {J.}~\bibnamefont {Mushkin}}, \bibinfo {author} {\bibfnamefont {J.}~\bibnamefont {Roulet}}, \bibinfo {author} {\bibfnamefont {B.}~\bibnamefont {Zackay}}, \bibinfo {author} {\bibfnamefont {M.}~\bibnamefont {Zaldarriaga}},\ and\ \bibinfo {author} {\bibfnamefont {A.~K.}\ \bibnamefont {Mehta}},\ }\bibfield  {title} {\bibinfo {title} {Ias o3a catalog of binary black hole mergers},\ }\href {https://doi.org/10.5281/zenodo.15061562} {10.5281/zenodo.15061562} (\bibinfo {year} {2024})\BibitemShut {NoStop}%
\bibitem [{\citenamefont {{Abbott}}\ \emph {et~al.}(2023)\citenamefont {{Abbott}}, \citenamefont {{Abe}}, \citenamefont {{Acernese}} \emph {et~al.}}]{GWOSC1}%
  \BibitemOpen
  \bibfield  {author} {\bibinfo {author} {\bibfnamefont {R.}~\bibnamefont {{Abbott}}}, \bibinfo {author} {\bibfnamefont {H.}~\bibnamefont {{Abe}}}, \bibinfo {author} {\bibfnamefont {F.}~\bibnamefont {{Acernese}}}, \emph {et~al.},\ }\bibfield  {title} {\bibinfo {title} {{Open Data from the Third Observing Run of LIGO, Virgo, KAGRA, and GEO}},\ }\href {https://doi.org/10.3847/1538-4365/acdc9f} {\bibfield  {journal} {\bibinfo  {journal} {Astrophys. J. Supp.}\ }\textbf {\bibinfo {volume} {267}},\ \bibinfo {eid} {29} (\bibinfo {year} {2023})},\ \Eprint {https://arxiv.org/abs/2302.03676} {arXiv:2302.03676 [gr-qc]} \BibitemShut {NoStop}%
\bibitem [{\citenamefont {{Abbott}}\ \emph {et~al.}(2021{\natexlab{b}})\citenamefont {{Abbott}}, \citenamefont {{Abbott}}, \citenamefont {{Abraham}} \emph {et~al.}}]{GWOSC2}%
  \BibitemOpen
  \bibfield  {author} {\bibinfo {author} {\bibfnamefont {R.}~\bibnamefont {{Abbott}}}, \bibinfo {author} {\bibfnamefont {T.~D.}\ \bibnamefont {{Abbott}}}, \bibinfo {author} {\bibfnamefont {S.}~\bibnamefont {{Abraham}}}, \emph {et~al.},\ }\bibfield  {title} {\bibinfo {title} {{Open data from the first and second observing runs of Advanced LIGO and Advanced Virgo}},\ }\href {https://doi.org/10.1016/j.softx.2021.100658} {\bibfield  {journal} {\bibinfo  {journal} {SoftwareX}\ }\textbf {\bibinfo {volume} {13}},\ \bibinfo {eid} {100658} (\bibinfo {year} {2021}{\natexlab{b}})},\ \Eprint {https://arxiv.org/abs/1912.11716} {arXiv:1912.11716 [gr-qc]} \BibitemShut {NoStop}%
\bibitem [{\citenamefont {{Pratten}}\ \emph {et~al.}(2021)\citenamefont {{Pratten}}, \citenamefont {{Garc{\'\i}a-Quir{\'o}s}}, \citenamefont {{Colleoni}}, \citenamefont {{Ramos-Buades}}, \citenamefont {{Estell{\'e}s}}, \citenamefont {{Mateu-Lucena}}, \citenamefont {{Jaume}}, \citenamefont {{Haney}}, \citenamefont {{Keitel}}, \citenamefont {{Thompson}},\ and\ \citenamefont {{Husa}}}]{phenomxphm}%
  \BibitemOpen
  \bibfield  {author} {\bibinfo {author} {\bibfnamefont {G.}~\bibnamefont {{Pratten}}}, \bibinfo {author} {\bibfnamefont {C.}~\bibnamefont {{Garc{\'\i}a-Quir{\'o}s}}}, \bibinfo {author} {\bibfnamefont {M.}~\bibnamefont {{Colleoni}}}, \bibinfo {author} {\bibfnamefont {A.}~\bibnamefont {{Ramos-Buades}}}, \bibinfo {author} {\bibfnamefont {H.}~\bibnamefont {{Estell{\'e}s}}}, \bibinfo {author} {\bibfnamefont {M.}~\bibnamefont {{Mateu-Lucena}}}, \bibinfo {author} {\bibfnamefont {R.}~\bibnamefont {{Jaume}}}, \bibinfo {author} {\bibfnamefont {M.}~\bibnamefont {{Haney}}}, \bibinfo {author} {\bibfnamefont {D.}~\bibnamefont {{Keitel}}}, \bibinfo {author} {\bibfnamefont {J.~E.}\ \bibnamefont {{Thompson}}},\ and\ \bibinfo {author} {\bibfnamefont {S.}~\bibnamefont {{Husa}}},\ }\bibfield  {title} {\bibinfo {title} {{Computationally efficient models for the dominant and subdominant harmonic modes of precessing binary black holes}},\ }\href {https://doi.org/10.1103/PhysRevD.103.104056} {\bibfield  {journal} {\bibinfo  {journal} {\prd}\ }\textbf {\bibinfo {volume} {103}},\ \bibinfo {eid} {104056} (\bibinfo {year} {2021})},\ \Eprint {https://arxiv.org/abs/2004.06503} {arXiv:2004.06503 [gr-qc]} \BibitemShut {NoStop}%
\bibitem [{\citenamefont {{Dietrich}}\ \emph {et~al.}(2019)\citenamefont {{Dietrich}}, \citenamefont {{Samajdar}}, \citenamefont {{Khan}}, \citenamefont {{Johnson-McDaniel}}, \citenamefont {{Dudi}},\ and\ \citenamefont {{Tichy}}}]{dietrich19}%
  \BibitemOpen
  \bibfield  {author} {\bibinfo {author} {\bibfnamefont {T.}~\bibnamefont {{Dietrich}}}, \bibinfo {author} {\bibfnamefont {A.}~\bibnamefont {{Samajdar}}}, \bibinfo {author} {\bibfnamefont {S.}~\bibnamefont {{Khan}}}, \bibinfo {author} {\bibfnamefont {N.~K.}\ \bibnamefont {{Johnson-McDaniel}}}, \bibinfo {author} {\bibfnamefont {R.}~\bibnamefont {{Dudi}}},\ and\ \bibinfo {author} {\bibfnamefont {W.}~\bibnamefont {{Tichy}}},\ }\bibfield  {title} {\bibinfo {title} {{Improving the NRTidal model for binary neutron star systems}},\ }\href {https://doi.org/10.1103/PhysRevD.100.044003} {\bibfield  {journal} {\bibinfo  {journal} {Phys. Rev. D}\ }\textbf {\bibinfo {volume} {100}},\ \bibinfo {eid} {044003} (\bibinfo {year} {2019})},\ \Eprint {https://arxiv.org/abs/1905.06011} {arXiv:1905.06011 [gr-qc]} \BibitemShut {NoStop}%
\bibitem [{\citenamefont {Ruess}(2015)}]{ruess15}%
  \BibitemOpen
  \bibfield  {author} {\bibinfo {author} {\bibfnamefont {N.}~\bibnamefont {Ruess}},\ }\href@noop {} {\bibinfo {title} {It only gets much worse}},\ \bibinfo {howpublished} {Song, on the album \textit{Grand Romantic}} (\bibinfo {year} {2015}),\ \bibinfo {note} {audio recording}\BibitemShut {NoStop}%
\bibitem [{\citenamefont {{Barbarino}}\ \emph {et~al.}(2021)\citenamefont {{Barbarino}}, \citenamefont {{Sollerman}}, \citenamefont {{Taddia}}, \citenamefont {{Fremling}}, \citenamefont {{Karamehmetoglu}}, \citenamefont {{Arcavi}}, \citenamefont {{Gal-Yam}}, \citenamefont {{Laher}}, \citenamefont {{Schulze}}, \citenamefont {{Wozniak}},\ and\ \citenamefont {{Yan}}}]{barbarino21}%
  \BibitemOpen
  \bibfield  {author} {\bibinfo {author} {\bibfnamefont {C.}~\bibnamefont {{Barbarino}}}, \bibinfo {author} {\bibfnamefont {J.}~\bibnamefont {{Sollerman}}}, \bibinfo {author} {\bibfnamefont {F.}~\bibnamefont {{Taddia}}}, \bibinfo {author} {\bibfnamefont {C.}~\bibnamefont {{Fremling}}}, \bibinfo {author} {\bibfnamefont {E.}~\bibnamefont {{Karamehmetoglu}}}, \bibinfo {author} {\bibfnamefont {I.}~\bibnamefont {{Arcavi}}}, \bibinfo {author} {\bibfnamefont {A.}~\bibnamefont {{Gal-Yam}}}, \bibinfo {author} {\bibfnamefont {R.}~\bibnamefont {{Laher}}}, \bibinfo {author} {\bibfnamefont {S.}~\bibnamefont {{Schulze}}}, \bibinfo {author} {\bibfnamefont {P.}~\bibnamefont {{Wozniak}}},\ and\ \bibinfo {author} {\bibfnamefont {L.}~\bibnamefont {{Yan}}},\ }\bibfield  {title} {\bibinfo {title} {{Type Ic supernovae from the (intermediate) Palomar Transient Factory}},\ }\href {https://doi.org/10.1051/0004-6361/202038890} {\bibfield  {journal} {\bibinfo  {journal} {Astron. Astrophys.}\ }\textbf {\bibinfo {volume} {651}},\ \bibinfo {eid} {A81} (\bibinfo {year} {2021})},\ \Eprint {https://arxiv.org/abs/2010.08392} {arXiv:2010.08392 [astro-ph.SR]} \BibitemShut {NoStop}%
\bibitem [{\citenamefont {{Chi-Kit Cheong}}\ and\ \citenamefont {{Rosswog}}(2026)}]{cheong26}%
  \BibitemOpen
  \bibfield  {author} {\bibinfo {author} {\bibfnamefont {P.}~\bibnamefont {{Chi-Kit Cheong}}}\ and\ \bibinfo {author} {\bibfnamefont {S.}~\bibnamefont {{Rosswog}}},\ }\bibfield  {title} {\bibinfo {title} {{Microphysical Constraints on Sub-solar Mass Neutron Star Formation in Collapsar Disks}},\ }\href {https://doi.org/10.48550/arXiv.2612.07422} {\bibfield  {journal} {\bibinfo  {journal} {arXiv e-prints}\ ,\ \bibinfo {eid} {arXiv:2612.07422}} (\bibinfo {year} {2026})},\ \Eprint {https://arxiv.org/abs/2612.07422} {arXiv:2612.07422 [astro-ph.HE]} \BibitemShut {NoStop}%
\bibitem [{\citenamefont {{Pessi}}\ \emph {et~al.}(2025)\citenamefont {{Pessi}}, \citenamefont {{Desai}}, \citenamefont {{Prieto}},\ and\ \citenamefont {{Kochanek}}}]{pessi25}%
  \BibitemOpen
  \bibfield  {author} {\bibinfo {author} {\bibfnamefont {T.}~\bibnamefont {{Pessi}}}, \bibinfo {author} {\bibfnamefont {D.~D.}\ \bibnamefont {{Desai}}}, \bibinfo {author} {\bibfnamefont {J.~L.}\ \bibnamefont {{Prieto}}},\ and\ \bibinfo {author} {\bibfnamefont {C.~S.~o.}\ \bibnamefont {{Kochanek}}},\ }\bibfield  {title} {\bibinfo {title} {{Supernova rates and luminosity functions from ASAS-SN: II. 2014--2017 core-collapse supernovae and their subtypes}},\ }\href {https://doi.org/10.1051/0004-6361/202556799} {\bibfield  {journal} {\bibinfo  {journal} {Astron. Astrophys.}\ }\textbf {\bibinfo {volume} {703}},\ \bibinfo {eid} {A34} (\bibinfo {year} {2025})},\ \Eprint {https://arxiv.org/abs/2508.10985} {arXiv:2508.10985 [astro-ph.HE]} \BibitemShut {NoStop}%
\bibitem [{\citenamefont {{Ho}}\ \emph {et~al.}(2023)\citenamefont {{Ho}}, \citenamefont {{Perley}}, \citenamefont {{Gal-Yam}} \emph {et~al.}}]{ho23}%
  \BibitemOpen
  \bibfield  {author} {\bibinfo {author} {\bibfnamefont {A.~Y.~Q.}\ \bibnamefont {{Ho}}}, \bibinfo {author} {\bibfnamefont {D.~A.}\ \bibnamefont {{Perley}}}, \bibinfo {author} {\bibfnamefont {A.}~\bibnamefont {{Gal-Yam}}}, \emph {et~al.},\ }\bibfield  {title} {\bibinfo {title} {{A Search for Extragalactic Fast Blue Optical Transients in ZTF and the Rate of AT2018cow-like Transients}},\ }\href {https://doi.org/10.3847/1538-4357/acc533} {\bibfield  {journal} {\bibinfo  {journal} {Astrophys. J.}\ }\textbf {\bibinfo {volume} {949}},\ \bibinfo {eid} {120} (\bibinfo {year} {2023})},\ \Eprint {https://arxiv.org/abs/2105.08811} {arXiv:2105.08811 [astro-ph.HE]} \BibitemShut {NoStop}%
\bibitem [{\citenamefont {Moe}\ \emph {et~al.}(2014)\citenamefont {Moe}, \citenamefont {Brady}, \citenamefont {Stephens} \emph {et~al.}}]{GraceDB}%
  \BibitemOpen
  \bibfield  {author} {\bibinfo {author} {\bibfnamefont {B.}~\bibnamefont {Moe}}, \bibinfo {author} {\bibfnamefont {P.}~\bibnamefont {Brady}}, \bibinfo {author} {\bibfnamefont {B.}~\bibnamefont {Stephens}}, \emph {et~al.},\ }\href {https://dcc.ligo.org/LIGO-T1400365/public} {\emph {\bibinfo {title} {{GraceDB}: A Gravitational Wave Candidate Event Database}}},\ \bibinfo {type} {Tech. Rep.}\ \bibinfo {number} {LIGO-T1400365-v5}\ (\bibinfo  {institution} {LIGO Scientific Collaboration},\ \bibinfo {year} {2014})\BibitemShut {NoStop}%
\bibitem [{\citenamefont {{Chaudhary}}\ \emph {et~al.}(2024)\citenamefont {{Chaudhary}}, \citenamefont {{Toivonen}}, \citenamefont {{Waratkar}}, \citenamefont {{Mo}} \emph {et~al.}}]{chaudhary24}%
  \BibitemOpen
  \bibfield  {author} {\bibinfo {author} {\bibfnamefont {S.~S.}\ \bibnamefont {{Chaudhary}}}, \bibinfo {author} {\bibfnamefont {A.}~\bibnamefont {{Toivonen}}}, \bibinfo {author} {\bibfnamefont {G.}~\bibnamefont {{Waratkar}}}, \bibinfo {author} {\bibfnamefont {G.}~\bibnamefont {{Mo}}}, \emph {et~al.},\ }\bibfield  {title} {\bibinfo {title} {{Low-latency gravitational wave alert products and their performance at the time of the fourth LIGO-Virgo-KAGRA observing run}},\ }\href {https://doi.org/10.1073/pnas.2316474121} {\bibfield  {journal} {\bibinfo  {journal} {Proceedings of the National Academy of Science}\ }\textbf {\bibinfo {volume} {121}},\ \bibinfo {eid} {e2316474121} (\bibinfo {year} {2024})},\ \Eprint {https://arxiv.org/abs/2308.04545} {arXiv:2308.04545 [astro-ph.HE]} \BibitemShut {NoStop}%
\bibitem [{\citenamefont {{Singer}}\ and\ \citenamefont {{Price}}(2016)}]{bayestar}%
  \BibitemOpen
  \bibfield  {author} {\bibinfo {author} {\bibfnamefont {L.~P.}\ \bibnamefont {{Singer}}}\ and\ \bibinfo {author} {\bibfnamefont {L.~R.}\ \bibnamefont {{Price}}},\ }\bibfield  {title} {\bibinfo {title} {{Rapid Bayesian position reconstruction for gravitational-wave transients}},\ }\href {https://doi.org/10.1103/PhysRevD.93.024013} {\bibfield  {journal} {\bibinfo  {journal} {\prd}\ }\textbf {\bibinfo {volume} {93}},\ \bibinfo {eid} {024013} (\bibinfo {year} {2016})},\ \Eprint {https://arxiv.org/abs/1508.03634} {arXiv:1508.03634 [gr-qc]} \BibitemShut {NoStop}%
\bibitem [{\citenamefont {{Arnett}}(1982)}]{arnett82}%
  \BibitemOpen
  \bibfield  {author} {\bibinfo {author} {\bibfnamefont {W.~D.}\ \bibnamefont {{Arnett}}},\ }\bibfield  {title} {\bibinfo {title} {{Type I supernovae. I - Analytic solutions for the early part of the light curve}},\ }\href {https://doi.org/10.1086/159681} {\bibfield  {journal} {\bibinfo  {journal} {\apj}\ }\textbf {\bibinfo {volume} {253}},\ \bibinfo {pages} {785} (\bibinfo {year} {1982})}\BibitemShut {NoStop}%
\bibitem [{\citenamefont {{Isi}}\ \emph {et~al.}(2018)\citenamefont {{Isi}}, \citenamefont {{Smith}}, \citenamefont {{Vitale}}, \citenamefont {{Massinger}}, \citenamefont {{Kanner}},\ and\ \citenamefont {{Vajpeyi}}}]{BCR}%
  \BibitemOpen
  \bibfield  {author} {\bibinfo {author} {\bibfnamefont {M.}~\bibnamefont {{Isi}}}, \bibinfo {author} {\bibfnamefont {R.}~\bibnamefont {{Smith}}}, \bibinfo {author} {\bibfnamefont {S.}~\bibnamefont {{Vitale}}}, \bibinfo {author} {\bibfnamefont {T.~J.}\ \bibnamefont {{Massinger}}}, \bibinfo {author} {\bibfnamefont {J.}~\bibnamefont {{Kanner}}},\ and\ \bibinfo {author} {\bibfnamefont {A.}~\bibnamefont {{Vajpeyi}}},\ }\bibfield  {title} {\bibinfo {title} {{Enhancing confidence in the detection of gravitational waves from compact binaries using signal coherence}},\ }\href {https://doi.org/10.1103/PhysRevD.98.042007} {\bibfield  {journal} {\bibinfo  {journal} {\prd}\ }\textbf {\bibinfo {volume} {98}},\ \bibinfo {eid} {042007} (\bibinfo {year} {2018})},\ \Eprint {https://arxiv.org/abs/1803.09783} {arXiv:1803.09783 [gr-qc]} \BibitemShut {NoStop}%
\bibitem [{\citenamefont {{Messick}}\ \emph {et~al.}(2017)\citenamefont {{Messick}}, \citenamefont {{Blackburn}}, \citenamefont {{Brady}} \emph {et~al.}}]{gstlal}%
  \BibitemOpen
  \bibfield  {author} {\bibinfo {author} {\bibfnamefont {C.}~\bibnamefont {{Messick}}}, \bibinfo {author} {\bibfnamefont {K.}~\bibnamefont {{Blackburn}}}, \bibinfo {author} {\bibfnamefont {P.}~\bibnamefont {{Brady}}}, \emph {et~al.},\ }\bibfield  {title} {\bibinfo {title} {{Analysis framework for the prompt discovery of compact binary mergers in gravitational-wave data}},\ }\href {https://doi.org/10.1103/PhysRevD.95.042001} {\bibfield  {journal} {\bibinfo  {journal} {\prd}\ }\textbf {\bibinfo {volume} {95}},\ \bibinfo {eid} {042001} (\bibinfo {year} {2017})},\ \Eprint {https://arxiv.org/abs/1604.04324} {arXiv:1604.04324 [astro-ph.IM]} \BibitemShut {NoStop}%
\bibitem [{\citenamefont {{LIGO Scientific Collaboration}}\ and\ \citenamefont {{Virgo Collaboration}}(2019{\natexlab{a}})}]{S190901apGCN}%
  \BibitemOpen
  \bibfield  {author} {\bibinfo {author} {\bibnamefont {{LIGO Scientific Collaboration}}}\ and\ \bibinfo {author} {\bibnamefont {{Virgo Collaboration}}},\ }\bibfield  {title} {\bibinfo {title} {{LIGO/Virgo S190901ap: Identification of a GW compact binary merger candidate}},\ }\href@noop {} {\bibfield  {journal} {\bibinfo  {journal} {GRB Coordinates Network}\ }\textbf {\bibinfo {volume} {25606}},\ \bibinfo {pages} {1} (\bibinfo {year} {2019}{\natexlab{a}})}\BibitemShut {NoStop}%
\bibitem [{\citenamefont {{Abbott}}\ \emph {et~al.}(2024)\citenamefont {{Abbott}}, \citenamefont {{Abbott}}, \citenamefont {{Acernese}} \emph {et~al.}}]{GWTC2.1}%
  \BibitemOpen
  \bibfield  {author} {\bibinfo {author} {\bibfnamefont {R.}~\bibnamefont {{Abbott}}}, \bibinfo {author} {\bibfnamefont {T.~D.}\ \bibnamefont {{Abbott}}}, \bibinfo {author} {\bibfnamefont {F.}~\bibnamefont {{Acernese}}}, \emph {et~al.},\ }\bibfield  {title} {\bibinfo {title} {{GWTC-2.1: Deep extended catalog of compact binary coalescences observed by LIGO and Virgo during the first half of the third observing run}},\ }\href {https://doi.org/10.1103/PhysRevD.109.022001} {\bibfield  {journal} {\bibinfo  {journal} {Phys. Rev. D}\ }\textbf {\bibinfo {volume} {109}},\ \bibinfo {eid} {022001} (\bibinfo {year} {2024})},\ \Eprint {https://arxiv.org/abs/2108.01045} {arXiv:2108.01045 [gr-qc]} \BibitemShut {NoStop}%
\bibitem [{\citenamefont {{F{\"o}rster}}\ \emph {et~al.}(2021)\citenamefont {{F{\"o}rster}}, \citenamefont {{Cabrera-Vives}}, \citenamefont {{Castillo-Navarrete}} \emph {et~al.}}]{alerce}%
  \BibitemOpen
  \bibfield  {author} {\bibinfo {author} {\bibfnamefont {F.}~\bibnamefont {{F{\"o}rster}}}, \bibinfo {author} {\bibfnamefont {G.}~\bibnamefont {{Cabrera-Vives}}}, \bibinfo {author} {\bibfnamefont {E.}~\bibnamefont {{Castillo-Navarrete}}}, \emph {et~al.},\ }\bibfield  {title} {\bibinfo {title} {{The Automatic Learning for the Rapid Classification of Events (ALeRCE) Alert Broker}},\ }\href {https://doi.org/10.3847/1538-3881/abe9bc} {\bibfield  {journal} {\bibinfo  {journal} {Astron. J.}\ }\textbf {\bibinfo {volume} {161}},\ \bibinfo {eid} {242} (\bibinfo {year} {2021})},\ \Eprint {https://arxiv.org/abs/2008.03303} {arXiv:2008.03303 [astro-ph.IM]} \BibitemShut {NoStop}%
\bibitem [{\citenamefont {{Liu}}\ \emph {et~al.}(2025)\citenamefont {{Liu}}, \citenamefont {{Zhang}}, \citenamefont {{Yu}}, \citenamefont {{Du}}, \citenamefont {{Li}}, \citenamefont {{Wu}},\ and\ \citenamefont {{Dai}}}]{transfit}%
  \BibitemOpen
  \bibfield  {author} {\bibinfo {author} {\bibfnamefont {L.-D.}\ \bibnamefont {{Liu}}}, \bibinfo {author} {\bibfnamefont {Y.-H.}\ \bibnamefont {{Zhang}}}, \bibinfo {author} {\bibfnamefont {Y.-W.}\ \bibnamefont {{Yu}}}, \bibinfo {author} {\bibfnamefont {Z.-X.}\ \bibnamefont {{Du}}}, \bibinfo {author} {\bibfnamefont {J.-Y.}\ \bibnamefont {{Li}}}, \bibinfo {author} {\bibfnamefont {G.-L.}\ \bibnamefont {{Wu}}},\ and\ \bibinfo {author} {\bibfnamefont {Z.-G.}\ \bibnamefont {{Dai}}},\ }\bibfield  {title} {\bibinfo {title} {{TransFit: An Efficient Framework for Transient Light-curve Fitting with Time-dependent Radiative Diffusion}},\ }\href {https://doi.org/10.3847/1538-4357/adfed6} {\bibfield  {journal} {\bibinfo  {journal} {\apj}\ }\textbf {\bibinfo {volume} {992}},\ \bibinfo {eid} {20} (\bibinfo {year} {2025})},\ \Eprint {https://arxiv.org/abs/2505.13825} {arXiv:2505.13825 [astro-ph.HE]} \BibitemShut {NoStop}%
\bibitem [{\citenamefont {{Sarin}}\ \emph {et~al.}(2024)\citenamefont {{Sarin}}, \citenamefont {{H{\"u}bner}}, \citenamefont {{Omand}} \emph {et~al.}}]{redback}%
  \BibitemOpen
  \bibfield  {author} {\bibinfo {author} {\bibfnamefont {N.}~\bibnamefont {{Sarin}}}, \bibinfo {author} {\bibfnamefont {M.}~\bibnamefont {{H{\"u}bner}}}, \bibinfo {author} {\bibfnamefont {C.~M.~B.}\ \bibnamefont {{Omand}}}, \emph {et~al.},\ }\bibfield  {title} {\bibinfo {title} {{REDBACK: a Bayesian inference software package for electromagnetic transients}},\ }\href {https://doi.org/10.1093/mnras/stae1238} {\bibfield  {journal} {\bibinfo  {journal} {Mon. Not. R. Astron. Soc.}\ }\textbf {\bibinfo {volume} {531}},\ \bibinfo {pages} {1203} (\bibinfo {year} {2024})},\ \Eprint {https://arxiv.org/abs/2308.12806} {arXiv:2308.12806 [astro-ph.HE]} \BibitemShut {NoStop}%
\bibitem [{\citenamefont {{Piro}}\ \emph {et~al.}(2021)\citenamefont {{Piro}}, \citenamefont {{Haynie}},\ and\ \citenamefont {{Yao}}}]{piro21}%
  \BibitemOpen
  \bibfield  {author} {\bibinfo {author} {\bibfnamefont {A.~L.}\ \bibnamefont {{Piro}}}, \bibinfo {author} {\bibfnamefont {A.}~\bibnamefont {{Haynie}}},\ and\ \bibinfo {author} {\bibfnamefont {Y.}~\bibnamefont {{Yao}}},\ }\bibfield  {title} {\bibinfo {title} {{Shock Cooling Emission from Extended Material Revisited}},\ }\href {https://doi.org/10.3847/1538-4357/abe2b1} {\bibfield  {journal} {\bibinfo  {journal} {Astrophys. J.}\ }\textbf {\bibinfo {volume} {909}},\ \bibinfo {eid} {209} (\bibinfo {year} {2021})},\ \Eprint {https://arxiv.org/abs/2007.08543} {arXiv:2007.08543 [astro-ph.HE]} \BibitemShut {NoStop}%
\bibitem [{\citenamefont {{G{\'o}rski}}\ \emph {et~al.}(2005)\citenamefont {{G{\'o}rski}}, \citenamefont {{Hivon}}, \citenamefont {{Banday}}, \citenamefont {{Wandelt}}, \citenamefont {{Hansen}}, \citenamefont {{Reinecke}},\ and\ \citenamefont {{Bartelmann}}}]{healpix}%
  \BibitemOpen
  \bibfield  {author} {\bibinfo {author} {\bibfnamefont {K.~M.}\ \bibnamefont {{G{\'o}rski}}}, \bibinfo {author} {\bibfnamefont {E.}~\bibnamefont {{Hivon}}}, \bibinfo {author} {\bibfnamefont {A.~J.}\ \bibnamefont {{Banday}}}, \bibinfo {author} {\bibfnamefont {B.~D.}\ \bibnamefont {{Wandelt}}}, \bibinfo {author} {\bibfnamefont {F.~K.}\ \bibnamefont {{Hansen}}}, \bibinfo {author} {\bibfnamefont {M.}~\bibnamefont {{Reinecke}}},\ and\ \bibinfo {author} {\bibfnamefont {M.}~\bibnamefont {{Bartelmann}}},\ }\bibfield  {title} {\bibinfo {title} {{HEALPix: A Framework for High-Resolution Discretization and Fast Analysis of Data Distributed on the Sphere}},\ }\href {https://doi.org/10.1086/427976} {\bibfield  {journal} {\bibinfo  {journal} {Astrophys. J.}\ }\textbf {\bibinfo {volume} {622}},\ \bibinfo {pages} {759} (\bibinfo {year} {2005})},\ \Eprint {https://arxiv.org/abs/astro-ph/0409513} {arXiv:astro-ph/0409513 [astro-ph]} \BibitemShut {NoStop}%
\bibitem [{\citenamefont {{Singer}}\ \emph {et~al.}(2016{\natexlab{a}})\citenamefont {{Singer}}, \citenamefont {{Chen}}, \citenamefont {{Holz}} \emph {et~al.}}]{singer16a}%
  \BibitemOpen
  \bibfield  {author} {\bibinfo {author} {\bibfnamefont {L.~P.}\ \bibnamefont {{Singer}}}, \bibinfo {author} {\bibfnamefont {H.-Y.}\ \bibnamefont {{Chen}}}, \bibinfo {author} {\bibfnamefont {D.~E.}\ \bibnamefont {{Holz}}}, \emph {et~al.},\ }\bibfield  {title} {\bibinfo {title} {{Going the Distance: Mapping Host Galaxies of LIGO and Virgo Sources in Three Dimensions Using Local Cosmography and Targeted Follow-up}},\ }\href {https://doi.org/10.3847/2041-8205/829/1/L15} {\bibfield  {journal} {\bibinfo  {journal} {Astrophys. J. Lett.}\ }\textbf {\bibinfo {volume} {829}},\ \bibinfo {eid} {L15} (\bibinfo {year} {2016}{\natexlab{a}})},\ \Eprint {https://arxiv.org/abs/1603.07333} {arXiv:1603.07333 [astro-ph.HE]} \BibitemShut {NoStop}%
\bibitem [{\citenamefont {{Singer}}\ \emph {et~al.}(2016{\natexlab{b}})\citenamefont {{Singer}}, \citenamefont {{Chen}}, \citenamefont {{Holz}} \emph {et~al.}}]{singer16b}%
  \BibitemOpen
  \bibfield  {author} {\bibinfo {author} {\bibfnamefont {L.~P.}\ \bibnamefont {{Singer}}}, \bibinfo {author} {\bibfnamefont {H.-Y.}\ \bibnamefont {{Chen}}}, \bibinfo {author} {\bibfnamefont {D.~E.}\ \bibnamefont {{Holz}}}, \emph {et~al.},\ }\bibfield  {title} {\bibinfo {title} {{Supplement: {\textquotedblleft}Going the Distance: Mapping Host Galaxies of LIGO and Virgo Sources in Three Dimensions Using Local Cosmography and Targeted Follow-up{\textquotedblright} (2016, ApJL, 829, L15)}},\ }\href {https://doi.org/10.3847/0067-0049/226/1/10} {\bibfield  {journal} {\bibinfo  {journal} {Astrophys. J. Supp.}\ }\textbf {\bibinfo {volume} {226}},\ \bibinfo {eid} {10} (\bibinfo {year} {2016}{\natexlab{b}})},\ \Eprint {https://arxiv.org/abs/1605.04242} {arXiv:1605.04242 [astro-ph.IM]} \BibitemShut {NoStop}%
\bibitem [{\citenamefont {{Aghanim}}\ \emph {et~al.}(2020)\citenamefont {{Aghanim}}, \citenamefont {{Akrami}}, \citenamefont {{Ashdown}} \emph {et~al.}}]{planck18}%
  \BibitemOpen
  \bibfield  {author} {\bibinfo {author} {\bibfnamefont {N.}~\bibnamefont {{Aghanim}}}, \bibinfo {author} {\bibfnamefont {Y.}~\bibnamefont {{Akrami}}}, \bibinfo {author} {\bibfnamefont {M.}~\bibnamefont {{Ashdown}}}, \emph {et~al.},\ }\bibfield  {title} {\bibinfo {title} {{Planck 2018 results. VI. Cosmological parameters}},\ }\href {https://doi.org/10.1051/0004-6361/201833910} {\bibfield  {journal} {\bibinfo  {journal} {Astron. Astrophys.}\ }\textbf {\bibinfo {volume} {641}},\ \bibinfo {eid} {A6} (\bibinfo {year} {2020})},\ \Eprint {https://arxiv.org/abs/1807.06209} {arXiv:1807.06209 [astro-ph.CO]} \BibitemShut {NoStop}%
\bibitem [{\citenamefont {{Veitch}}\ \emph {et~al.}(2015)\citenamefont {{Veitch}}, \citenamefont {{Raymond}}, \citenamefont {{Farr}} \emph {et~al.}}]{veitch15}%
  \BibitemOpen
  \bibfield  {author} {\bibinfo {author} {\bibfnamefont {J.}~\bibnamefont {{Veitch}}}, \bibinfo {author} {\bibfnamefont {V.}~\bibnamefont {{Raymond}}}, \bibinfo {author} {\bibfnamefont {B.}~\bibnamefont {{Farr}}}, \emph {et~al.},\ }\bibfield  {title} {\bibinfo {title} {{Parameter estimation for compact binaries with ground-based gravitational-wave observations using the LALInference software library}},\ }\href {https://doi.org/10.1103/PhysRevD.91.042003} {\bibfield  {journal} {\bibinfo  {journal} {\prd}\ }\textbf {\bibinfo {volume} {91}},\ \bibinfo {eid} {042003} (\bibinfo {year} {2015})},\ \Eprint {https://arxiv.org/abs/1409.7215} {arXiv:1409.7215 [gr-qc]} \BibitemShut {NoStop}%
\bibitem [{\citenamefont {{LIGO Scientific Collaboration}}\ and\ \citenamefont {{Virgo Collaboration}}(2019{\natexlab{b}})}]{S190910dGCN2}%
  \BibitemOpen
  \bibfield  {author} {\bibinfo {author} {\bibnamefont {{LIGO Scientific Collaboration}}}\ and\ \bibinfo {author} {\bibnamefont {{Virgo Collaboration}}},\ }\bibfield  {title} {\bibinfo {title} {{LIGO/Virgo S190910d: Updated Sky Localization}},\ }\href@noop {} {\bibfield  {journal} {\bibinfo  {journal} {GRB Coordinates Network}\ }\textbf {\bibinfo {volume} {25723}},\ \bibinfo {pages} {1} (\bibinfo {year} {2019}{\natexlab{b}})}\BibitemShut {NoStop}%
\bibitem [{\citenamefont {{LIGO Scientific Collaboration}}\ and\ \citenamefont {{Virgo Collaboration}}(2019{\natexlab{c}})}]{S190910hGCN2}%
  \BibitemOpen
  \bibfield  {author} {\bibinfo {author} {\bibnamefont {{LIGO Scientific Collaboration}}}\ and\ \bibinfo {author} {\bibnamefont {{Virgo Collaboration}}},\ }\bibfield  {title} {\bibinfo {title} {{LIGO/Virgo S190910h: Updated Sky Localization}},\ }\href@noop {} {\bibfield  {journal} {\bibinfo  {journal} {GRB Coordinates Network}\ }\textbf {\bibinfo {volume} {25778}},\ \bibinfo {pages} {1} (\bibinfo {year} {2019}{\natexlab{c}})}\BibitemShut {NoStop}%
\bibitem [{\citenamefont {{LIGO Scientific Collaboration}}\ and\ \citenamefont {{Virgo Collaboration}}(2019{\natexlab{d}})}]{S190901apGCN2}%
  \BibitemOpen
  \bibfield  {author} {\bibinfo {author} {\bibnamefont {{LIGO Scientific Collaboration}}}\ and\ \bibinfo {author} {\bibnamefont {{Virgo Collaboration}}},\ }\bibfield  {title} {\bibinfo {title} {{LIGO/Virgo S190901ap: Updated Sky Localization}},\ }\href@noop {} {\bibfield  {journal} {\bibinfo  {journal} {GRB Coordinates Network}\ }\textbf {\bibinfo {volume} {25614}},\ \bibinfo {pages} {1} (\bibinfo {year} {2019}{\natexlab{d}})}\BibitemShut {NoStop}%
\bibitem [{\citenamefont {{LIGO Scientific Collaboration}}\ \emph {et~al.}(2025{\natexlab{a}})\citenamefont {{LIGO Scientific Collaboration}}, \citenamefont {{VIRGO Collaboration}},\ and\ \citenamefont {{KAGRA Collaboration}}}]{S250818kGCN1}%
  \BibitemOpen
  \bibfield  {author} {\bibinfo {author} {\bibnamefont {{LIGO Scientific Collaboration}}}, \bibinfo {author} {\bibnamefont {{VIRGO Collaboration}}},\ and\ \bibinfo {author} {\bibnamefont {{KAGRA Collaboration}}},\ }\bibfield  {title} {\bibinfo {title} {{LIGO/Virgo/KAGRA S250818k: Properties of the low-significance GW compact binary merger candidate potentially associated with AT 2025ulz}},\ }\href@noop {} {\bibfield  {journal} {\bibinfo  {journal} {GRB Coordinates Network}\ }\textbf {\bibinfo {volume} {41437}},\ \bibinfo {pages} {1} (\bibinfo {year} {2025}{\natexlab{a}})}\BibitemShut {NoStop}%
\bibitem [{\citenamefont {{LIGO Scientific Collaboration}}\ \emph {et~al.}(2025{\natexlab{b}})\citenamefont {{LIGO Scientific Collaboration}}, \citenamefont {{VIRGO Collaboration}},\ and\ \citenamefont {{KAGRA Collaboration}}}]{S250818kGCN2}%
  \BibitemOpen
  \bibfield  {author} {\bibinfo {author} {\bibnamefont {{LIGO Scientific Collaboration}}}, \bibinfo {author} {\bibnamefont {{VIRGO Collaboration}}},\ and\ \bibinfo {author} {\bibnamefont {{KAGRA Collaboration}}},\ }\bibfield  {title} {\bibinfo {title} {{LIGO/Virgo/KAGRA S250818k: Updated Sky localization and EM Bright Classification}},\ }\href@noop {} {\bibfield  {journal} {\bibinfo  {journal} {GRB Coordinates Network}\ }\textbf {\bibinfo {volume} {41440}},\ \bibinfo {pages} {1} (\bibinfo {year} {2025}{\natexlab{b}})}\BibitemShut {NoStop}%
\bibitem [{\citenamefont {{Morozova}}\ \emph {et~al.}(2015)\citenamefont {{Morozova}}, \citenamefont {{Piro}}, \citenamefont {{Renzo}} \emph {et~al.}}]{morozova15}%
  \BibitemOpen
  \bibfield  {author} {\bibinfo {author} {\bibfnamefont {V.}~\bibnamefont {{Morozova}}}, \bibinfo {author} {\bibfnamefont {A.~L.}\ \bibnamefont {{Piro}}}, \bibinfo {author} {\bibfnamefont {M.}~\bibnamefont {{Renzo}}}, \emph {et~al.},\ }\bibfield  {title} {\bibinfo {title} {{Light Curves of Core-collapse Supernovae with Substantial Mass Loss Using the New Open-source SuperNova Explosion Code (SNEC)}},\ }\href {https://doi.org/10.1088/0004-637X/814/1/63} {\bibfield  {journal} {\bibinfo  {journal} {Astrophys. J.}\ }\textbf {\bibinfo {volume} {814}},\ \bibinfo {eid} {63} (\bibinfo {year} {2015})},\ \Eprint {https://arxiv.org/abs/1505.06746} {arXiv:1505.06746 [astro-ph.HE]} \BibitemShut {NoStop}%
\bibitem [{\citenamefont {Alléné}\ \emph {et~al.}(2025)\citenamefont {Alléné}, \citenamefont {Aubin}, \citenamefont {Bentara} \emph {et~al.}}]{MBTA}%
  \BibitemOpen
  \bibfield  {author} {\bibinfo {author} {\bibfnamefont {C.}~\bibnamefont {Alléné}}, \bibinfo {author} {\bibfnamefont {F.}~\bibnamefont {Aubin}}, \bibinfo {author} {\bibfnamefont {I.}~\bibnamefont {Bentara}}, \emph {et~al.},\ }\bibfield  {title} {\bibinfo {title} {The mbta pipeline for detecting compact binary coalescences in the fourth ligo-virgo-kagra observing run},\ }\href {https://doi.org/10.1088/1361-6382/add234} {\bibfield  {journal} {\bibinfo  {journal} {Classical and Quantum Gravity}\ }\textbf {\bibinfo {volume} {42}},\ \bibinfo {pages} {105009} (\bibinfo {year} {2025})}\BibitemShut {NoStop}%
\bibitem [{\citenamefont {{LIGO Scientific Collaboration}}\ \emph {et~al.}(2025{\natexlab{c}})\citenamefont {{LIGO Scientific Collaboration}}, \citenamefont {{VIRGO Collaboration}},\ and\ \citenamefont {{KAGRA Collaboration}}}]{S251112cmGCN1}%
  \BibitemOpen
  \bibfield  {author} {\bibinfo {author} {\bibnamefont {{LIGO Scientific Collaboration}}}, \bibinfo {author} {\bibnamefont {{VIRGO Collaboration}}},\ and\ \bibinfo {author} {\bibnamefont {{KAGRA Collaboration}}},\ }\bibfield  {title} {\bibinfo {title} {{LIGO/Virgo/KAGRA S251112cm: Identification of a GW compact binary merger candidate}},\ }\href@noop {} {\bibfield  {journal} {\bibinfo  {journal} {GRB Coordinates Network}\ }\textbf {\bibinfo {volume} {42650}},\ \bibinfo {pages} {1} (\bibinfo {year} {2025}{\natexlab{c}})}\BibitemShut {NoStop}%
\bibitem [{\citenamefont {{LIGO Scientific Collaboration}}\ \emph {et~al.}(2025{\natexlab{d}})\citenamefont {{LIGO Scientific Collaboration}}, \citenamefont {{VIRGO Collaboration}},\ and\ \citenamefont {{KAGRA Collaboration}}}]{S251112cmGCN2}%
  \BibitemOpen
  \bibfield  {author} {\bibinfo {author} {\bibnamefont {{LIGO Scientific Collaboration}}}, \bibinfo {author} {\bibnamefont {{VIRGO Collaboration}}},\ and\ \bibinfo {author} {\bibnamefont {{KAGRA Collaboration}}},\ }\bibfield  {title} {\bibinfo {title} {{LIGO/Virgo/KAGRA S251112cm: Updated Sky localization and false alarm rate estimate}},\ }\href@noop {} {\bibfield  {journal} {\bibinfo  {journal} {GRB Coordinates Network}\ }\textbf {\bibinfo {volume} {42690}},\ \bibinfo {pages} {1} (\bibinfo {year} {2025}{\natexlab{d}})}\BibitemShut {NoStop}%
\end{thebibliography}%
